\documentclass[aps,prl,reprint,superscriptaddress]{revtex4-2}
\usepackage{amsmath,amssymb}
\usepackage{graphicx}
\begin{document}
\title{Measuring Quantum Recoil with Mean Optical Forces}
\author{Qingsong Tao}
\thanks{Correspondence to \mbox{taoqingsong23@mails.ucas.ac.cn} (Q.T.) and \mbox{ningzhou@ucas.ac.cn} (N.Z.).}
\affiliation{School of Physics and Optoelectronic Engineering, Hangzhou Institute for Advanced Study, University of Chinese Academy of Sciences, Hangzhou 310024, China}
\author{Yixuan Lu}
\affiliation{School of Physics and Optoelectronic Engineering, Hangzhou Institute for Advanced Study, University of Chinese Academy of Sciences, Hangzhou 310024, China}
\author{Peng Wang}
\affiliation{School of Physics and Optoelectronic Engineering, Hangzhou Institute for Advanced Study, University of Chinese Academy of Sciences, Hangzhou 310024, China}
\author{Ning Zhou}
\thanks{Correspondence to \mbox{taoqingsong23@mails.ucas.ac.cn} (Q.T.) and \mbox{ningzhou@ucas.ac.cn} (N.Z.).}
\affiliation{School of Physics and Optoelectronic Engineering, Hangzhou Institute for Advanced Study, University of Chinese Academy of Sciences, Hangzhou 310024, China}
\begin{abstract}
A force averaged over many photons can reveal the quantum backaction of light. Two ideal scatterers with identical force maps can differ nearly fourteenfold in momentum diffusion. For lossless elastic scattering, mean forces measured at one point with three pairs of masks give the particle's diffusion trace in the original coherent beam. For beams of nonzero solid angle, six coherent settings are optimal over reciprocal unitary ports of arbitrary finite order, including nonlocal ports. With a uniform finite budget, only multiples of the trace are universally recoverable linear functionals.
\end{abstract}
\maketitle

Light that reveals a particle's position also disturbs its motion. Random photon kicks heat a levitated particle even where the mean force vanishes~\cite{jain2016}, and correlations between the light and the motion it drives can squeeze the scattered field~\cite{levMilitaru2022}. Near the motional ground state, reached by cavity~\cite{levDelic2020} or feedback cooling~\cite{levMagrini2021,levTebb2021}, recoil can dominate decoherence~\cite{levTebb2021}. Recoil is possible even if the beam emerges unchanged at equilibrium. A small displacement excites modes whose scattering phases govern both recoil and the restoring force~\cite{rachbauer2024,hupfl2026}.

Scattering theory predicts recoil for a known sphere~\cite{maurer2023,maurer2024}. Wavefront shaping, used to stiffen optical traps~\cite{scTaylor2015,scKleine2025}, also offers control over heating. H\"upfl et al.~\cite{hupfl2026} minimized heating at fixed total stiffness. Marot et al.~\cite{marot2026} controlled axial heating by varying the wavefront and power at fixed axial stiffness.

\begin{figure}[t]
\includegraphics[width=\columnwidth]{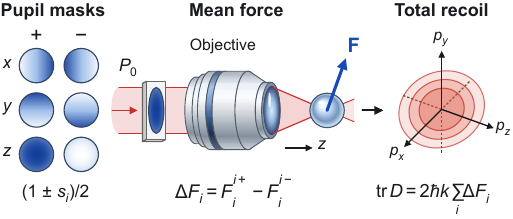}
\caption{\label{fig:scheme}Six masks, one particle position. Darker blue denotes higher amplitude transmission. Both masks in a pair probe the same force component at fixed incident power $P_0$ before the mask. Their differences, summed and multiplied by $2\hbar k$, yield the diffusion trace in the original beam. The contours illustrate the spread in momentum.}
\end{figure}

\begin{figure*}
\includegraphics[width=\textwidth]{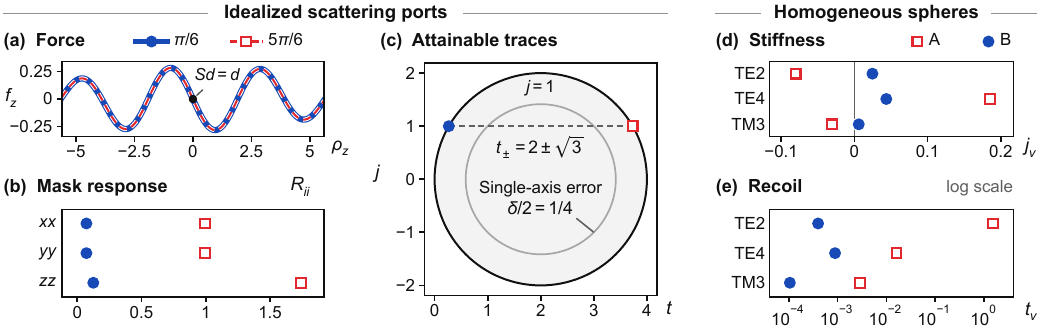}
\caption{\label{fig:phase}Full-angle illumination by an azimuthally polarized multipole of order three. (a),(b) The ideal ports share a force map (axial cut shown) but respond differently to the masks. (c) Their phases place them at opposite ends of the $j=1$ chord, with a recoil ratio of 13.93. The single-axis minimax error falls from $1/2$ at the center through $1/4$ on the inner circle to zero on the rim. (d),(e) For two homogeneous spheres with matched central stiffness, partial waves can cancel in stiffness and add in recoil (log scale).}
\end{figure*}

How much of this quantum backaction can we infer from mean forces without knowing the scattering matrix? We hold the particle fixed and change the illumination with three pairs of amplitude masks (Fig.~\ref{fig:scheme}). The three force differences determine how fast the particle's total momentum variance grows in the original beam. They distinguish two ideal scatterers with identical force maps and the same complex output at equilibrium [Fig.~\ref{fig:phase}(a)].

Let $d(\mathbf s)$ be the normalized transverse angular spectrum of a coherent beam of power $P_0$ and vacuum wave number $k$. In lossless elastic scattering a unitary operator $S$ gives the total output $Sd$~\cite{waterman1971}. The operator $K_i$ multiplies each plane wave by its direction cosine $s_i$. The impulse transferred to the particle in units of $\hbar k$ is $Q_i=K_i-S^\dagger K_i S$, the generator of translations in scattering theory~\cite{scAmbichl2017,scHorodynski2020}. For a probe with coherence operator $G$ and power $P_0\operatorname{Tr}G$, momentum balance gives $f_i(G)=cF_i(G)/P_0=\operatorname{Tr}(GQ_i)$~\cite{liu2019,aunon2013}.

At fixed position in the original beam $P=dd^\dagger$, the symmetrized impulse covariance grows at rate $D$, the two-sided force noise spectrum at zero frequency~\cite{clerk2010}. Poisson photon statistics restore the squared mean impulse subtracted in the single-photon variance, giving~\cite{hupfl2026}
\begin{equation}
 \mathcal D_{ij}=\frac{cD_{ij}}{\hbar kP_0}
 =\operatorname{Re}\langle Q_i d,Q_j d\rangle .
 \label{eq:gram}
\end{equation}

In the object frame, a displacement $\rho_\ell/k$ along axis $\ell$ adds $\mathrm i\rho_\ell K_\ell d$ to the incident field to first order. The masks $(1\pm s_\ell)/2$ excite the same mode at fixed position by favoring larger or smaller momentum components along $\ell$. Normalizing both force readings $f_i^{\ell\pm}$ to the power $P_0$ before masking and taking the inner product linear in its second argument, we obtain
\begin{gather}
 R_{i\ell}=2(f_i^{\ell+}-f_i^{\ell-}),\quad
 \mathcal J_{i\ell}=-\partial_{\rho_\ell}f_i(P),\label{eq:forces}\\
 R_{i\ell}+\mathrm i\mathcal J_{i\ell}=2\langle Q_i d,K_\ell d\rangle .
 \label{eq:response}
\end{gather}
Subtracting the forces isolates the interference between $d$ and $K_\ell d$ even at full modulation. Displacement probes it a quarter cycle away. The symmetric part of $(kP_0/c)\mathcal J$ gives the stiffness.

Elastic scattering preserves the magnitude of photon momentum, so $\sum_i(K_i-Q_i)^2=\sum_i K_i^2=I$ and $\sum_i Q_i^2=\sum_i(K_iQ_i+Q_iK_i)$. Hence $t=\operatorname{tr}\mathcal D=\operatorname{tr}R$. When the optical response is fast on mechanical time scales~\cite{clerk2010,aspelmeyer2014}, the recoil heating power for mass $M_b$ is
\begin{equation}
 \dot E_{\rm rec}=\frac{\operatorname{tr}D}{2M_b}
 =\frac{\hbar k}{M_b}\sum_i(F_i^{i+}-F_i^{i-}).
 \label{eq:power}
\end{equation}
For a plane wave the axial force gives $\operatorname{tr}D=2\hbar k F_\parallel$~\cite{sayyad2026}. Away from equilibrium, work by the mean force enters separately. For cold absorption into empty channels carried by the object, with no reemission or other momentum escape, $t=\operatorname{tr}R-P_{\rm abs}/P_0$~\cite{supplement}.
\nocite{levRahman2023,levGonzalez2023}

The position information in scattered light~\cite{scBouchet2021,scHorodynski2021} depends on which modes one collects~\cite{levTebb2019,levDinter2026}. For the full coherent output at fixed laboratory phase, the quantum Fisher information rate is $\dot H=4D/\hbar^2$~\cite{hupfl2026,supplement}, a consequence of the pure-state generator relation~\cite{braunstein1994,jakubec2026}. The same six forces that quantify recoil thus give the trace of the quantum Fisher information rate for position.

Elastic scattering constrains the two quadratures of Eq.~(\ref{eq:response}) because the incident and outgoing momentum amplitudes $y=(K_i d)_i$ and $b=(S^\dagger K_i Sd)_i$ both have unit norm. Writing $j=\operatorname{tr}\mathcal J$ for the normalized stiffness trace gives
\begin{equation}
 \langle b,y\rangle=1-(t+\mathrm i j)/2,\qquad (t-2)^2+j^2\le4 .
 \label{eq:disk}
\end{equation}
The two traces locate a point in a disk [Fig.~\ref{fig:phase}(c)]. They fix the projection $\alpha y$ of the impulse $x=y-b$ onto $y$, with $\alpha=(t-\mathrm i j)/2$. The squared norm of the residual, $\delta=\|x-\alpha y\|^2=1-|\langle b,y\rangle|^2$, bounds the uncertainty in the recoil along any axis. On the rim $x=\alpha y$, so $\mathcal D=tA$ with $A_{i\ell}=\langle K_i d,K_\ell d\rangle$. At zero optical force, subtracting the common mean direction $\mathbf a$ gives $j^2\le4(1-|\mathbf a|^2)t-t^2$. At $\mathbf a=0$ and $j=1$, the extra term $-t^2$ turns $t\ge1/4$ [Eq.~(78) of Ref.~\cite{hupfl2026}] into $2-\sqrt3\le t\le2+\sqrt3$.

To reach every point in the disk we illuminate from all directions with an azimuthally polarized multipole of order three and azimuthal index zero about $z$. Its even intensity gives $A=\operatorname{diag}(4,4,7)/15$. Consider an ideal reciprocal scatterer that multiplies the orthogonal modes $K_i d$ by $e^{-\mathrm i\phi_i}$ and leaves their orthogonal complement unchanged. The centered beam passes through this port unchanged, $Sd=d$. Its laboratory output has derivative $\mathrm i(e^{-\mathrm i\phi_i}-1)K_i d$ with respect to $\rho_i$.

\begin{figure*}
\includegraphics[width=\textwidth]{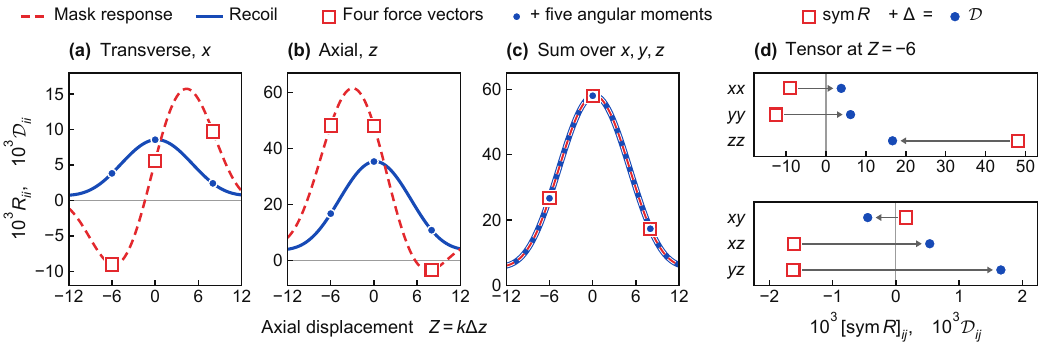}
\caption{\label{fig:sign}A single objective ($\cos\beta=0.45$, half-angle $\beta$) focuses an $x$-polarized beam of unit filling onto a rigid three-sphere cluster. (a),(b) Mask response $R_{ii}$ (dashed) and recoil $\mathcal D_{ii}$ from field derivatives (solid). (c) The traces coincide because $\Delta$ is traceless. Four tetrahedral force vectors suffice for the trace (squares at $Z=-6,0,8$). Dots include five angular moments of the unmasked output. (d) Arrows take $\operatorname{sym}R$ to $\mathcal D$ at $Z=-6$. The two scales differ.}
\end{figure*}

With $a_i=A_{ii}$ and $a(\rho)=\langle d,e^{\mathrm i\rho\cdot K}d\rangle$, the interference of the incident field with the three shifted modes gives~\cite{supplement}
\begin{equation}
 \mathbf f(\rho)=-\nabla_\rho\sum_i
 \frac{\sin\phi_i}{a_i}(\partial_{\rho_i}a)^2 .
 \label{eq:static}
\end{equation}
Parity eliminates all third moments, leaving only the sines of the phases in the force map and its central gradients, $\mathcal J_{ii}=2a_i\sin\phi_i$. The masks supply the missing cosines through $R_{ii}=\mathcal D_{ii}=2a_i(1-\cos\phi_i)$. Setting all phases to $\pi/6$ or all to $5\pi/6$ gives the same force map with $\mathcal J=A$. The two values $t=2\mp\sqrt3$ attain the lower and upper limits of Eq.~(\ref{eq:disk}) at $j=1$, giving a heating ratio of $7+4\sqrt3$ at equal mass, power and frequency. Across stable and unstable equilibria, $\langle b,y\rangle=\sum_i a_i e^{-\mathrm i\phi_i}$ fills the unit disk because the three phasors can close a triangle or align.

A centered homogeneous lossless sphere gives the incident multipole a global phase. Displacement couples it to transverse electric (TE) orders 2 and 4 and transverse magnetic (TM) order 3. Relative to the incident eigenvalue, these channels have eigenvalues $z_\nu$ with respective weights $w_\nu=8/21,15/28,1/12$ summed over axes. The signed contributions $-2w_\nu\operatorname{Im}z_\nu$ to $j$ can cancel. In $t$ each phase enters through a squared distance, $w_\nu|1-z_\nu|^2$. Since $\langle b,y\rangle=\sum_\nu w_\nu z_\nu$, the residual measures the spread of the three phases,
\begin{equation}
 \delta= t-\frac{t^2+j^2}{4}
 =\sum_{\mu<\nu} w_\mu w_\nu |z_\mu-z_\nu|^2 .
 \label{eq:spread}
\end{equation}

At $ka=2.5$, two spheres of radius $a$ with refractive indices $n_A\simeq1.74552587$ and $n_B\simeq2.78399069$ have zero central force and numerically matched stiffnesses, $\mathcal J_{xx}=\mathcal J_{yy}=0.01997$ and $\mathcal J_{zz}=0.03411$ to the digits shown. Their outputs differ only in phase at the center, but their forces separate upon displacement~\cite{supplement}. In A the TE2 wave partly cancels the TE4 restoring force. At $174^\circ$ its relative eigenvalue is nearly as far from unity as possible, so TE2 alone accounts for $98.8\%$ of the recoil. In B all three phases lie near $-2^\circ$ and reinforce the stiffness with little recoil. At equal power and frequency their diffusion traces ($t\simeq1.54$ and $1.39\times10^{-3}$) differ by a factor of 1109~\cite{supplement}.

To see what drops out of the trace, consider the second moment $B_{i\ell}=\int s_i s_\ell|Sd|^2d\Omega$ of the total output, including interference with the direct beam. Expanding Eq.~(\ref{eq:gram}) gives
\begin{equation}
 \mathcal D=\operatorname{sym}R+\Delta,\qquad \Delta=B-A .
 \label{eq:tensor}
\end{equation}
For the centered scatterers in Fig.~\ref{fig:phase}, $B=A$. To examine how angular redistribution affects the measurement, we turn to an asymmetric three-sphere cluster illuminated through a single objective. For this trap~\cite{ashkin1986} (Fig.~\ref{fig:sign}), a multipole calculation~\cite{nieminen2011,mackowski1996,beutel2024} at $Z=k\Delta z=-6$ from focus gives $R_{xx}=-0.00906$ and $\mathcal D_{xx}=0.00382$. The angular correction reverses five signs ($xx,yy,xy,xz,yz$), including both transverse diagonal entries. Its trace vanishes since $\operatorname{tr}B=\operatorname{tr}A=1$.

Even a negative force difference guarantees positive recoil. For a unit vector $n$ write $X_{nn}=n^\top Xn$. Equation~(\ref{eq:response}) gives $4A_{nn}\mathcal D_{nn}\ge R_{nn}^2$. For invertible $A$, projecting the impulse amplitudes onto the real span of the three $K_jd$ yields $\mathcal D\succeq RA^{-1}R^\top/4$. Since the $\mathrm i K_jd$ span an orthogonal space under the real inner product, including the gradient adds $\mathcal J A^{-1}\mathcal J^\top/4$ to this bound.

To isolate the information in static forces, we vary the illumination at fixed position and orientation for a target beam of nonzero solid angle. A deterministic protocol may use earlier exact force vectors or projections to choose each positive trace-class probe. We require a uniform finite budget over reciprocal unitary ports, including those with nonlocal boundary conditions. For each port $S-I$ acts within finitely many complete multipole shells, with no common upper limit on the order.

\begin{figure}
\includegraphics[width=\columnwidth]{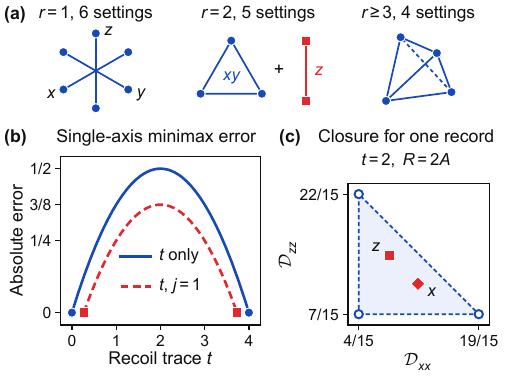}
\caption{\label{fig:limits}(a) One force projection per vertex. The 6, 5 and 4 settings use 6, 8 and 12 pure fields, respectively. (b) Single-axis minimax error at fixed $t$ (solid) and along the $j=1$ chord (dashed). At $t=2$ the errors are $1/2$ and $3/8$. (c) Projected closure for four tetrahedral force vectors with $t=2,R=2A$ and $j$ unspecified. Open vertices are limits. The diamond and square mark exchanges with an order-seven multipole about $x$ and $z$, respectively.}
\end{figure}

We seek the tightest error bound that holds for every allowed scatterer. For the beam of Fig.~\ref{fig:phase} and exact $t,j$, this minimax error along one axis is $\delta/2$. At fixed $t$ it peaks at $j=0$ and vanishes on the rim [Fig.~\ref{fig:limits}(b)].

For a real symmetric weight $C$ with extreme eigenvalues $\lambda_\pm$, let $q=t(1-t/4)$. The minimax errors in $C:\mathcal D=\operatorname{tr}(C^\top\mathcal D)$ given $t$ alone or both traces are
\begin{equation}
 (\mathcal E_t,\mathcal E_{t,j})
 =\frac{\lambda_+-\lambda_-}{2}\,(q,q-j^2/4) .
 \label{eq:risk}
\end{equation}
Taking $C=nn^\top$ selects the recoil along a unit vector $n$. For any other beam of nonzero solid angle and $0<t<4$, the first result remains exact and the second is an upper bound~\cite{supplement}.

The three nearly equal phases of sphere B place it close to the rim. Among ports sharing its $t$, specifying its $j$ lowers the single-axis minimax error from $49.98\%$ to $0.57\%$ of $t$. For A the error stays near $31\%$. If the object is known to be a homogeneous sphere in the beam of Fig.~\ref{fig:phase}, $B=A$ removes the ambiguity.

For any beam the upper bound follows from the real Gram matrix of the residuals $(Q_i-\alpha K_i)d$,
\begin{equation}
 W_\alpha=\mathcal D-\tfrac12\operatorname{sym}(tR+j\mathcal J)+|\alpha|^2A
 \succeq0 .
 \label{eq:W}
\end{equation}
The residual has trace $\delta$, so its unknown contribution along any axis lies in $[0,\delta]$. For $\alpha\ne0$ we project the forces from the masks $(1\pm\alpha n\cdot\mathbf s/|\alpha|)/2$ onto $n$. The midpoint estimate is
\begin{equation}
 \widehat{\mathcal D}_{nn}
 =2|\alpha|(f_n^+-f_n^-)-|\alpha|^2 A_{nn}+\delta/2 .
 \label{eq:axis}
\end{equation}
The first term is $(tR_{nn}+j\mathcal J_{nn})/2$. When only $t$ is known, we set $\alpha=t/2$ and replace $\delta$ by $q$, except at $t=0$ where the tensor vanishes.

Three more pairs $(1\pm\mathrm i s_\ell)/2$ measure $\mathcal J_{i\ell}=2(f_i^--f_i^+)$ without moving the particle. Together the force vectors give $R,\mathcal J$ and both traces. For any subsequent choice of $C$, we take the midpoint of $\delta[\lambda_-,\lambda_+]$ for $C:W_\alpha$. The three axial midpoints sum to $t+\delta/2$, so inside the disk they cannot describe a single tensor.

The ambiguity has a geometric origin. Any chord through the mean photon momentum inside the unit sphere can reproduce that mean by weighting its endpoints. Rotating the chord redistributes the fluctuations at fixed mean and total variance.

For the beam of Fig.~\ref{fig:phase} and any interior point, every allowed protocol admits a record shared by ports with zero force on $d$, $R=tA$ and $\mathcal J=jA$, hence positive definite stiffness for $j>0$. The closure of their recoil tensors is
\begin{equation}
 |\alpha|^2 A+\delta\{M=M^\top\succeq0:\operatorname{tr}M=1\}.
 \label{eq:range}
\end{equation}
At fixed force readings the output $Sd$ can vary~\cite{supplement} so that, in the limit, chords through $|1-\alpha|\mathbf s$ distribute $\delta$ among the eigenvectors of $M$ according to its eigenvalues. Concentrating $\delta$ along either extreme eigendirection of $C$ separates the limits by $2\mathcal E_{t,j}$. The shared estimate must miss at least one limit by half that distance or more.

Thus only multiples of the trace are universally recoverable linear functionals under a uniform finite budget. Exact recovery of an unknown $t$ requires the probes to span $K_iP+PK_i$ on at least one common path~\cite{heinosaari2013,supplement}. For coherence rank at most $r$ the minimum number of settings is
\begin{equation}
 N_{\rm tr}(r)=3+\lceil3/r\rceil ,
 \label{eq:rank}
\end{equation}
even with vector readout. The six masks of Fig.~\ref{fig:scheme} are optimal for $r=1$. Regular simplices attain all three minima with one force projection per vertex [Fig.~\ref{fig:limits}(a)]. Four pure fields can approximate the trace as the modulation $\epsilon$ tends to zero, but independent white readout noise then gives a variance growing as $\epsilon^{-2}$ at fixed exposure times.

At each tetrahedral vertex $n_a$, an equal incoherent mixture of three masked fields gives a force $\mathbf f_a$ equal to a common background plus $Rn_a/4$~\cite{supplement}. Projecting each force onto its vertex direction gives $t=3\sum_a n_a^\top\mathbf f_a$. Retaining the full vectors yields $R=3\sum_a\mathbf f_a n_a^\top$, still compatible with different recoil tensors [Fig.~\ref{fig:limits}(c)]. Five independent traceless second moments of the unmasked output intensity complete the tensor in Eq.~(\ref{eq:tensor}). Limited collection can bias this correction and even $t$ if the same aperture limits momentum-flux measurements of force~\cite{scFarre2010,scThalhammer2015}.

Motion between readings makes the choice of mask sequence important. For a silica sphere of radius $120\,\mathrm{nm}$ at $1064\,\mathrm{nm}$~\cite{malitson1965}, $Z=-6$ and $100\,\mathrm{mW}$, a preloaded $1\,\mathrm{mN/m}$ spring gives quasistatic trace biases of $+0.62\%$ for six masks and $+0.86\%$ for four mixtures. For the mask orientations in Fig.~S2(b) of Ref.~\cite{supplement}, separate equilibration under each of the twelve pure fields gives $+1.09\%$. This model neglects thermal motion, feedback dynamics and scattering by the support. A stiffer support or a full sequence much shorter than the mechanical response time can limit displacement.

The force map misses the distinction between the two ends of the $j=1$ chord because it samples only the sines of the phase shifts. At a single position the masks supply the cosines, revealing a nearly fourteenfold difference in diffusion. On the rim of the disk the two traces fix the full tensor, $\mathcal D=tA$. At interior points they set the exact worst-case error along any axis for the beam of Fig.~\ref{fig:phase}. In a levitation experiment one could use Eq.~(\ref{eq:power}) to estimate how much of the observed heating comes from photon recoil.

\begin{acknowledgments}
This work was supported by the National Natural Science Foundation of China (62005236) and the Research Funds of Hangzhou Institute for Advanced Study, UCAS.
\end{acknowledgments}
\bibliography{refs}
\end{document}


\title{Supplemental Material for Measuring Quantum Recoil with Mean Optical Forces}
\author{Qingsong Tao}
\thanks{Correspondence to \mbox{taoqingsong23@mails.ucas.ac.cn} (Q.T.) and \mbox{ningzhou@ucas.ac.cn} (N.Z.).}
\affiliation{School of Physics and Optoelectronic Engineering, Hangzhou Institute for Advanced Study, University of Chinese Academy of Sciences, Hangzhou 310024, China}
\author{Yixuan Lu}
\affiliation{School of Physics and Optoelectronic Engineering, Hangzhou Institute for Advanced Study, University of Chinese Academy of Sciences, Hangzhou 310024, China}
\author{Peng Wang}
\affiliation{School of Physics and Optoelectronic Engineering, Hangzhou Institute for Advanced Study, University of Chinese Academy of Sciences, Hangzhou 310024, China}
\author{Ning Zhou}
\thanks{Correspondence to \mbox{taoqingsong23@mails.ucas.ac.cn} (Q.T.) and \mbox{ningzhou@ucas.ac.cn} (N.Z.).}
\affiliation{School of Physics and Optoelectronic Engineering, Hangzhou Institute for Advanced Study, University of Chinese Academy of Sciences, Hangzhou 310024, China}
\begin{abstract}
A small displacement and a change in pupil transmission excite the same optical modes a quarter cycle apart. We use this relation to explain why two scatterers with identical force maps respond differently to amplitude masks. We derive the recoil trace from momentum balance, find the fewest settings needed to measure it and determine how much uncertainty remains along one axis.
\end{abstract}
\maketitle
\setcounter{secnumdepth}{1}
\renewcommand{\thesection}{S\arabic{section}}

\section{Momentum flux and coherent recoil}

Mean force measures the first moment of momentum transfer. The recoil in Eq.~(1) of the Letter depends on the second. We label vacuum channels by propagation direction and use $e^{-i\omega t}$. The inner product on $\mathcal H=L^2_\perp(S^2;\mathbb C^3)$ integrates both transverse polarizations over solid angle and is linear in its second argument. Free propagation gives $S=I$. On a distant sphere $Z_0\mathbf H_\pm=\pm\hat{\mathbf r}\times\mathbf E_\pm$, where $Z_0$ is the vacuum impedance and $+$ denotes outgoing waves. Because the electric and magnetic cross terms between incoming and outgoing waves cancel in the radial stress, each wave carries momentum flux equal to its power divided by $c$~\cite{liu2019}. For incident amplitude $u$ in units of $\sqrt{P_0}$, with $P_0$ the source power,
\begin{equation}
 f_i(uu^\dagger)=\frac{cF_i}{P_0}=\int s_i (|u|^2-|Su|^2)d\Omega
 =\langle u,Q_i u\rangle,\quad Q_i=K_i-B_i,\quad B_i=S^\dagger K_i S .
 \label{force}
\end{equation}
Here $K_i$ multiplies by $s_i$. The outgoing flux includes interference between $u$ and the scattered field $(S-I)u$. Ensemble averaging gives $f_i(G)=\operatorname{Tr}(GQ_i)$ for positive coherence operator $G=\mathbb E(uu^\dagger)$ and power $P_0\operatorname{Tr}G$~\cite{aunon2013}.

Consider a fixed object and a narrowband pulse of duration $\tau$ long compared with optical correlation and dwell times. The output annihilation operators $S\hat a$ give the impulse $\hat I_i=\hbar k\hat a^\dagger Q_i\hat a$. The coherent pulse has amplitude $\sqrt{\bar N}d$, with $\|d\|=1$ and mean photon number $\bar N=P_0\tau/(\hbar\omega)$. Commuting one annihilation operator past one creation operator gives
\begin{equation}
 \frac{\langle\hat I_i\hat I_j\rangle}{(\hbar k)^2}
 =\bar N^2\langle d,Q_i d\rangle\langle d,Q_jd\rangle
 +\bar N\langle Q_i d,Q_jd\rangle .
\end{equation}
Subtracting the product of mean impulses cancels the normally ordered term. The real part of the remaining term gives the symmetrized covariance, whose growth rate is
\begin{equation}
 D_{ij}=\frac{\hbar kP_0}{c}\mathcal D_{ij},\qquad
 \mathcal D_{ij}=\operatorname{Re}\langle Q_i d,Q_j d\rangle .
 \label{gram}
\end{equation}
Poisson fluctuations in photon number restore the product of mean impulses subtracted at fixed photon number. Other photon statistics can change the heating rate~\cite{rachbauer2024}. Thermal light can increase it~\cite{levRahman2023} and squeezing a suitable mode can reduce it~\cite{levGonzalez2023}. The recoil here refers to a coherent beam. The rank constraint applies to the force probes.

Translating the object by $\boldsymbol\rho/k$ at fixed laboratory phases gives
\begin{equation}
 S(\boldsymbol\rho)=e^{-i\boldsymbol\rho\cdot K} S e^{i\boldsymbol\rho\cdot K},
 \qquad \partial_{\rho_i}S(0)=iS Q_i .
\end{equation}
In physical coordinates $\mathbf r$, $\partial_{r_i}S(0)d=ikSQ_i d$~\cite{scHorodynski2020}. For the complete coherent output $|\psi_{\mathbf r}\rangle$, the log magnitude of the overlap is minus half the squared distance between the two output amplitudes. To second order in $\Delta\mathbf r$, this gives the quantum Fisher information matrix $H_{\mathbf r}(\tau)$~\cite{braunstein1994} through
\[
 \log|\langle\psi_{\mathbf r}|\psi_{\mathbf r+\Delta\mathbf r}\rangle|
 = -\tfrac18\,\Delta\mathbf r^\top H_{\mathbf r}(\tau)\Delta\mathbf r
 =-\frac{\tau}{2\hbar^2}\,\Delta\mathbf r^\top D\,\Delta\mathbf r .
\]
The information rate is therefore $\dot H_{\mathbf r}=4D/\hbar^2$~\cite{hupfl2026}. When the force noise is white across the mechanical band, its trace is $\operatorname{tr}\dot H_{\mathbf r}=8M_b\dot E_{\rm rec}/\hbar^2$. In the convention $S=I+iT_{\rm H}$ of Ref.~\cite{hupfl2026}, $\partial_{r_i}T_{\rm H}=kSQ_i$ and $D=\operatorname{Re}\Lambda$ in Eqs.~(17) and (18) of that work. The forces give the trace for the full output at fixed laboratory phase. A detector accesses only the modes it collects~\cite{levTebb2019,levDinter2026}.

In the pure-state formulation of Jakubec and Sinha~\cite{jakubec2026}, the position generator is the time integral of the force divided by $\hbar$ [their Eqs.~(19) and (31)]. Its covariance gives the same information rate in the long-pulse limit. Their equality between equilibrium position information and the Casimir force gradient [their Eq.~(26)] requires a Hamiltonian linear in position that commutes with itself at different positions. Neither condition enters the calculation for a driven coherent beam.

For a fixed object, the long-time impulse covariance samples the force noise at zero frequency~\cite{clerk2010}. The two-sided and one-sided symmetrized spectra satisfy $D_{ii}=S_{F_i}^{(2)}(0)=S_{F_i}^{(1)}(0^+)/2$ in $\mathrm{N}^2/\mathrm{Hz}$. The two-sided density is $D_{ii}$ with measure $d\omega/(2\pi)$ or $D_{ii}/(2\pi)$ with $d\omega$. Multiplying the latter by $4\pi$ gives the one-sided density per hertz~\cite{jain2016}. A mechanical oscillator samples the noise at the mechanical sidebands~\cite{clerk2010}. For a flat recoil spectrum across those frequencies, the Fokker--Planck momentum diffusion coefficient $D_{ii}/2$ gives a heating rate $\operatorname{tr}D/(2M_b)$ apart from work by the mean force, or $\sum_i D_{ii}/(2M_b\hbar\Omega_i)$ phonons per second for mechanical frequencies $\Omega_i$.

\section{Force differences and directional recoil}

Angular redistribution separates recoil from mask response in Fig.~3 of the Letter. Set $P=dd^\dagger$, $T_j=K_jP+PK_j$, $m_i(H)=\operatorname{Tr}(HB_i)$ and $U_{ij}=m_i(T_j)$. The incident and outgoing angular second moments are $A_{ij}=\langle d,K_iK_jd\rangle$ and $B_{ij}=\langle Sd,K_iK_j Sd\rangle$. With $B_iB_j=S^\dagger K_iK_j S$ by unitarity and $\operatorname{sym}X=(X+X^\top)/2$,
\begin{align}
 R_{ij}&=\operatorname{Tr}(Q_iT_j)=2\operatorname{Re}\langle Q_i d,K_j d\rangle=2A_{ij}-U_{ij},\\
 \mathcal D&=A+B-\operatorname{sym}U=\operatorname{sym}R+B-A,\qquad
 \operatorname{tr}\mathcal D=2-\sum_i m_i(T_i).
 \label{identity}
\end{align}
Since $\sum_i s_i^2=1$, $\operatorname{tr}(B-A)=0$ in Eq.~(8) of the Letter. The operator identity $\sum_i B_i^2=\sum_i K_i^2=I$ implies $\sum_i Q_i^2=\sum_i(K_i Q_i+Q_i K_i)$. The outer products of the masked fields $u_{j\pm}=(I\pm K_j)d/2$ differ by $T_j/2$, so $R_{ij}=2(f_i^{j+}-f_i^{j-})$. Both forces refer to the same source power even when the transmitted fractions $(1+A_{jj}\pm2\langle d,K_jd\rangle)/4$ differ greatly.

For $S=I+i\epsilon H+O(\epsilon^2)$ with $H$ Hermitian, the first-order term in $R_{ii}$ is $-i\epsilon\langle d,[K_i^2,H]d\rangle$. These terms cancel in the trace, explaining the large contributions of opposite sign in Fig.~3 of the Letter.

In the object frame, displacement changes the pupil phase of the original beam. Since the $K_i$ commute, $Q_i(\boldsymbol\rho)=e^{-i\boldsymbol\rho\cdot K}Q_i e^{i\boldsymbol\rho\cdot K}$. At the reference position the mask response and negative force gradient are
\begin{align}
 R_{ij}&=\langle d,(Q_iK_j+K_jQ_i)d\rangle,\\
 \mathcal J_{ij}&=-\partial_{\rho_j} f_i(P)=-i\langle d,[Q_i,K_j]d\rangle,\\
 R_{ij}+i\mathcal J_{ij}&=2\langle Q_i d,K_jd\rangle .
 \label{quadratures}
\end{align}
The masks add $K_jd$ to $d$ with opposite signs and halve the amplitudes, so the self terms cancel in the force difference. This isolates the real part of Eq.~(\ref{quadratures}) needed for the recoil trace. A displacement adds $i\rho_jK_jd$ to first order, selecting the imaginary part that sets the stiffness $(kP_0/c)\operatorname{sym}\mathcal J$~\cite{hupfl2026}.

\subsection{Projections of the impulse amplitudes}

Equip the optical fields with the real inner product $g(x,y)=\operatorname{Re}\langle x,y\rangle$. Set $x_i=Q_i d$, $y_i=K_i d$ and $t=\operatorname{tr}\mathcal D=\operatorname{tr}R$. For any real unit vector $n$, write $x_n=\sum_i n_i x_i$ and similarly for $y_n$, with $X_{nn}=n^\top Xn$. Since $R_{nn}/2=g(x_n,y_n)$, Cauchy--Schwarz gives
\begin{equation}
 4A_{nn}\mathcal D_{nn}\ge R_{nn}^2,\qquad
 D_{nn}\ge\frac{\hbar k c}{P_0 A_{nn}}(F_n^{n+}-F_n^{n-})^2\quad(A_{nn}>0).
 \label{single}
\end{equation}
Equivalently, the quadratic $\|x_n-a y_n\|^2=\mathcal D_{nn}-aR_{nn}+a^2A_{nn}$ has minimum $\mathcal D_{nn}-R_{nn}^2/(4A_{nn})$ at $a=R_{nn}/(2A_{nn})$. Equality requires $x_n=a y_n$ with this real coefficient. Only the magnitude of the difference matters. A zero difference implies just real orthogonality.

The Gram matrix $A$ of the $y_j$ is positive definite since a normalized square-integrable beam has support of positive solid angle and $n\cdot\mathbf s$ vanishes only on a great circle. Hence $A_{nn}=\int(n\cdot\mathbf s)^2|d|^2d\Omega>0$. Projecting $x_i$ onto $\mathcal Y=\operatorname{span}_{\mathbb R}\{y_j\}$ preserves the real inner products with $y_j$, namely $R_{ij}/2$. The orthogonal projector $\Pi$ therefore satisfies
\begin{equation}
 \Pi x_i=\tfrac12\sum_j(RA^{-1})_{ij}y_j,\qquad
 \mathcal D_\parallel=\tfrac14 RA^{-1}R^\top,\qquad
 \mathcal D_\perp=\mathcal D-\mathcal D_\parallel\succeq0 .
 \label{proj}
\end{equation}
The two recoil contributions are the Gram matrices of the projections and their residuals. Equivalently, the real Gram matrix of $(x_i,y_j)$ and its Schur complement satisfy
\begin{equation}
 \begin{pmatrix}\mathcal D&R/2\\R^\top/2&A\end{pmatrix}\succeq0,\qquad
 \min_{v\in\mathbb R^3}\left\|\sum_i u_i x_i+\sum_j v_j y_j\right\|^2
 =u^\top\mathcal D_\perp u .
\end{equation}

The line spanned by $y_n$ lies in $\mathcal Y$, so the squared projection norms satisfy
\begin{equation}
 \frac{R_{nn}^2}{4A_{nn}}\le(\mathcal D_\parallel)_{nn}\le\mathcal D_{nn}.
\end{equation}
Equality on the left holds exactly when $\Pi x_n$ is a real multiple of $y_n$, or equivalently when $R^\top n$ is proportional to $An$. Equality on the right holds precisely for $x_n\in\mathcal Y$. For diagonal $A$, including the other pupil directions raises the bound along $i$ by $\sum_{j\ne i}R_{ij}^2/(4A_{jj})$. Symmetrizing $R$ before projection discards measured cross terms.

Measuring the force gradient supplies the other quadrature in Eq.~(\ref{quadratures}). For any polarization, $\langle y_j,i y_k\rangle=iA_{jk}$ is purely imaginary. Thus $\mathcal Y$ and $i\mathcal Y$ are orthogonal under $g$, with $g(x_i,i y_j)=-\mathcal J_{ij}/2$. Projecting onto their direct sum gives
\begin{equation}
 4\mathcal D\succeq RA^{-1}R^\top+\mathcal J A^{-1}\mathcal J^\top .
 \label{joint}
\end{equation}
The second projection has coefficients $-(\mathcal J A^{-1})_{ij}/2$ in the basis $i y_j$. The residual Gram matrix is positive semidefinite and vanishes exactly when all $x_i$ lie in the complex span of the $y_j$. The four tetrahedral probes in Sec.~\ref{sec:tetra} give $R$. Equation~(\ref{joint}) also needs the full gradient, including its antisymmetric part.

Projecting onto $d$ alone gives $\mathcal D_{nn}\ge f_n(P)^2$, or $F_n(P)^2\le\Phi D_{nn}$ for photon flux $\Phi=P_0/(\hbar\omega)$ [Eqs.~(15)--(18) of Ref.~\cite{hupfl2026}]. Either this bound or $(\mathcal D_\parallel)_{nn}$ can be stronger. When $f_n(P)=0$, Eq.~(\ref{proj}) gives a positive bound precisely when $R^\top n\ne0$.

At zero mean force along $n$, $x_n$ is orthogonal to $d$ and $B_n d=y_n-x_n$, where $B_n=\sum_i n_i B_i$. Thus the imaginary part of $\langle x_n,B_n d\rangle$ is unchanged on subtracting the mean from $B_n$. Cauchy--Schwarz gives $\mathcal J_{nn}^2\le4\mathcal D_{nn}\operatorname{Var}_{Sd}(n\cdot K)$, the stiffness bound of Ref.~\cite{hupfl2026}, Eq.~(74).

In the singular case $A_{nn}=0$, we have $y_n=0$ and $Rn=Un=\mathcal J n=0$, so the product bound in Eq.~(\ref{single}) is saturated for every $x_n$ and cannot be divided by $A_{nn}$. Restricting the projection to the support of $A$ replaces $A^{-1}$ by the Moore--Penrose inverse without assuming continuity across rank changes.

\section{The stiffness and recoil traces}

The two coordinates in Fig.~2(c) of the Letter come from a single complex overlap between incident and outgoing momentum amplitudes. In the direct sum of three copies of $\mathcal H$, set $y=(y_i)$, $b=(B_i d)$ and $x=y-b$, so $\|y\|=\|b\|=1$ and $\|x\|^2=t$. Summing Eq.~(\ref{quadratures}) over the diagonal gives
\begin{equation}
 z=\langle b,y\rangle=1-(t+ij)/2,\qquad j=\operatorname{tr}\mathcal J .
\end{equation}
By Cauchy--Schwarz, $|z|\le1$. Projecting $x$ onto $y$ gives the complex coefficient $\langle y,x\rangle=1-\bar z=(t-ij)/2$ and squared residual norm
\begin{equation}
 \delta=\|x-(t-ij)y/2\|^2=t-(t^2+j^2)/4=1-|z|^2 .
 \label{disk}
\end{equation}
On the rim, equality in Cauchy--Schwarz requires $b=\bar z y$ and hence $x_i=(t-ij)y_i/2$ for every component. The two traces then fix $\mathcal D=R=tA$ and $\mathcal J=jA$.

Let $\mathbf a$ and $\mathbf m$ denote the mean incident and outgoing directions. Subtracting the component along $d$ from each $y_i$ and $B_i d$ leaves vectors with inner product $z-\mathbf a\cdot\mathbf m$ and squared norms $1-|\mathbf a|^2$ and $1-|\mathbf m|^2$. Applying Cauchy--Schwarz again gives
\begin{equation}
 [t-2(1-\mathbf a\cdot\mathbf m)]^2+j^2
 \le4(1-|\mathbf a|^2)(1-|\mathbf m|^2).
\end{equation}
At a zero of the optical force, $\mathbf a=\mathbf m$, so $j^2\le4(1-|\mathbf a|^2)t-t^2$ is necessary. Retaining only the imaginary part, as in the stiffness argument of Eqs.~(74)--(78) of Ref.~\cite{hupfl2026}, gives $j^2\le4(1-|\mathbf a|^2)t$. In the plane-wave limit $|\mathbf a|=1$, we recover $j=0$ and $t=2\mathbf a\cdot\mathbf f(P)$~\cite{sayyad2026}.

\subsection{Ports transparent to the centered beam}

If only the sine of a scattering phase enters the force, two distinct phases can give the same force map. Choose a unit polar axis $v$ and define the real azimuthal harmonics
\begin{equation}
 m_l^{(v)}=\frac{P_l^1(\cos\theta)\hat{\boldsymbol\phi}}{\sqrt{4\pi l(l+1)/(2l+1)}},\qquad l\ge1 .
\end{equation}
With consistent real phases, these harmonics are proportional to $\hat{\mathbf r}\times\nabla_{S^2}P_l(\cos\theta)$. The associated Legendre recurrence $(2l+1)xP_l^1=lP_{l+1}^1+(l+1)P_{l-1}^1$ and the normalization $\int_{-1}^1 (P_l^1)^2dx=2l(l+1)/(2l+1)$ give, for $K_v=v\cdot K$,
\begin{equation}
 K_vm_l=\kappa_lm_{l+1}+\kappa_{l-1}m_{l-1},\quad
 \kappa_l^2=\frac{l(l+2)}{(2l+1)(2l+3)}
 =\frac14\left(1-\frac3{4(l+1)^2-1}\right).
\end{equation}
The lower-order term vanishes at $l=1$. For the beam $d=m_3^{(z)}$ in Fig.~2 of the Letter, integrating the intensity over azimuth gives the density of $u=s_z$, $p(u)=21(1-u^2)(5u^2-1)^2/32$. This normalized density has second moment $7/15=\kappa_2^2+\kappa_3^2$. Azimuthal symmetry gives $A=\operatorname{diag}(4,4,7)/15$, and inversion symmetry eliminates all odd moments. With $a_i=A_{ii}$, the four modes $d,e_i=y_i/\sqrt{a_i}$ are orthonormal.

Set $P_i=e_i e_i^\dagger$, $\eta_i=e^{-i\phi_i}-1$ and $S=I+\sum_i\eta_i P_i$. This unitary port shifts the three mode phases and leaves $d$ unchanged. For $Ju(\mathbf s)=\overline{u(-\mathbf s)}$ we have $Jd=-d$, $Je_i=e_i$ and $JSJ=S^\dagger$, establishing reciprocity. A direction cosine couples a third-order harmonic only to orders two through four, so the port has finite order in the object frame.

At displacement $\boldsymbol\rho$, write $u_\rho=e^{i\boldsymbol\rho\cdot K}d$ and $a=\langle d,u_\rho\rangle$. Inversion symmetry makes this characteristic function real and even. Its derivatives give
\begin{equation}
 c_i=\langle e_i,u_\rho\rangle=-i\partial_i a/\sqrt{a_i},
 \qquad h_{li}=\langle u_\rho,K_l e_i\rangle=-\partial_l\partial_i a/\sqrt{a_i}.
\end{equation}
The output in the object frame is $u_\rho+\sum_i\eta_i c_i e_i$. The vanishing third moments imply $P_i K_l P_j=0$, leaving only interference with the incident field in the momentum difference. Direct expansion gives $Q_l=-\sum_i(\eta_i K_lP_i+\bar\eta_i P_iK_l)$. Both calculations yield
\begin{equation}
 f_l=-2\operatorname{Re}\sum_i\eta_i c_i h_{li}
 =-\partial_l\sum_i\frac{\sin\phi_i}{a_i}(\partial_i a)^2 .
 \label{map}
\end{equation}
Equation~(\ref{map}) holds for arbitrary three-dimensional displacements. The axial cut in Fig.~2(a) of the Letter follows by setting $a=\int_{-1}^1p(u)\cos(\rho_z u)\,du$. At the center, $\nabla a=0$ and $\nabla\nabla a=-A$, so $\mathbf f=0$ and $\mathcal J_{li}=2\delta_{li}a_i\sin\phi_i$.

The laboratory output is $d+e^{-i\boldsymbol\rho\cdot K}\sum_i\eta_i c_i e_i$. Its derivatives at the center, $i\eta_i y_i$, have the same Gram matrix as the impulse amplitudes $Q_i d=(1-e^{i\phi_i})y_i$. The masked output $(d\pm e^{-i\phi_i}y_i)/2$ carries momentum $\pm A_{li}\cos\phi_i/2$ along $l$, compared with $\pm A_{li}/2$ on input. Hence
\begin{equation}
 f_l^{i\pm}=\pm A_{li}(1-\cos\phi_i)/2,\qquad
 R_{li}=\mathcal D_{li}=2\delta_{li}a_i(1-\cos\phi_i).
\end{equation}
The common phases $\pi/6$ and $5\pi/6$ have equal sines, giving identical force maps and $\mathcal J=A\succ0$. Their opposite cosines give a central recoil trace ratio of $(2+\sqrt3)/(2-\sqrt3)=7+4\sqrt3$, also the heating ratio for equal mass, power and frequency. At $j=1$ the mask differences distinguish the chord endpoints, where the residual in Eq.~(\ref{disk}) vanishes.

\subsection{Reaching any point of the disk}

For these ports $z=\sum_i a_i e^{-i\phi_i}$. To reach any $z=r e^{i\theta}$ with $0\le r\le1$, choose
\begin{equation}
 -\phi_z=\theta,\qquad -\phi_{x,y}=\theta\pm\beta,\qquad
 \cos\beta=(15r-7)/8 .
\end{equation}
The sum $e^{i\theta}(7+8\cos\beta)/15$ vanishes for any $\theta$ at $r=0$. At $r=1$ the phases must coincide modulo $2\pi$ because all weights are positive. The angles $\theta=0,\pi,\mp\pi/2$ then give $(t,j)=(0,0),(4,0),(2,\pm2)$, respectively. All these ports have zero central force, but stability depends on the individual phases. For example, $\phi_x=-\pi/2$ and $\phi_y=\phi_z=\pi/2$ give a positive stiffness trace despite an unstable $x$ direction. Covering the disk requires varying the force map, since the central gradient fixes each sine and leaves only discrete choices for the cosines.

\section{Partial waves of a homogeneous sphere}

The three partial waves in Figs.~2(d) and 2(e) of the Letter enter through displacement. For an isotropic lossless sphere~\cite{waterman1971,nieminen2011}, the eigenvalues $s_l^{\rm TE},s_l^{\rm TM}$ are independent of azimuthal index and have unit modulus. The centered input $d=m_3^{(z)}$ acquires only the phase factor $s_3^{\rm TE}$, giving $B=A$ and zero force. Rotations about $z$ and reflections in planes containing $z$ make $R,\mathcal J,\mathcal D$ diagonal with equal transverse entries.

Write $\lambda_l=l(l+1)$ and use the normalized harmonics $\mathbf X_{lm}=\mathbf s\times\nabla_S Y_{lm}/\sqrt{\lambda_l}$ for TE and $\nabla_S Y_{lm}/\sqrt{\lambda_l}$ for TM. Under direction reversal they acquire factors $(-1)^l$ and $(-1)^{l+1}$, respectively. Since $s_i$ has order one and $d=\mathbf X_{30}$, angular momentum addition and parity allow only TE2, TE4 and TM3 in $s_i d$.

Let $p_L$ be the squared norm in order $L$ of the scalar fields $s_iY_{30}$, summed over $i$. Only $L=2,4$ contribute. The identities $\sum_i s_i\nabla_Ss_i=0$ and $\sum_i|\nabla_Ss_i|^2=2$ give
\begin{equation}
 p_2+p_4=1,\qquad 6p_2+20p_4=\sum_i\|\nabla_S(s_iY_{30})\|^2=14 .
\end{equation}
Thus $(p_2,p_4)=(3,4)/7$. Applying the product rule to the spherical Laplacian of $\bar Y_{Lm}Y_{30}$ and integrating against $s_i$, whose Laplacian is $-2s_i$, gives
\begin{equation}
 \langle\mathbf X_{Lm},s_i d\rangle
 =\frac{\lambda_L+12-2}{2\sqrt{12\lambda_L}}\langle Y_{Lm},s_iY_{30}\rangle .
\end{equation}
The squared prefactors $8/9$ and $15/16$ determine the TE weights, leaving the remainder for TM3. The azimuthal recurrence for $s_z d$ gives the axial weights directly. In the order TE2, TE4, TM3 we find
\begin{equation}
 w=(8/21,15/28,1/12),\qquad w_z=(8/35,5/21,0),\qquad w_x=w_y=(w-w_z)/2 .
\end{equation}

Denote the channel projectors by $\Pi_\nu$ and set $z_\nu=\overline{s_3^{\rm TE}}s_\nu$. Then $B_i d=\sum_\nu\bar z_\nu\Pi_\nu K_i d$. The complex response and individual trace contributions are
\begin{align}
 H_i&=R_{ii}+i\mathcal J_{ii}=2\sum_\nu w_{i\nu}(1-z_\nu),\\
 t_\nu&=w_\nu|1-z_\nu|^2,\qquad j_\nu=-2w_\nu\operatorname{Im}z_\nu .
\end{align}
Expanding the squared distances between relative eigenvalues gives
\begin{equation}
 \sum_{\mu<\nu} w_\mu w_\nu |z_\mu-z_\nu|^2
 =1-\left|\sum_\nu w_\nu z_\nu\right|^2=t(1-t/4)-j^2/4 .
\end{equation}
The sum over translations gives $z=\sum_\nu w_\nu z_\nu$, so the phase spread in Eq.~(7) of the Letter is precisely $\delta$ in Eq.~(\ref{disk}). It vanishes only when all three relative eigenvalues coincide.

\subsection{Matching two central gradients}

For size parameter $x=ka$, real refractive index $n$ and unit relative permeability, define $\psi_l(u)=u j_l(u)$ and $\chi_l(u)=u y_l(u)$ in terms of spherical Bessel functions. In our convention the boundary conditions give
\begin{align}
 s_l&=1-2U/(U+iV),\\
 U&=\psi_l(nx)\psi_l'(x)-\xi\psi_l'(nx)\psi_l(x),\\
 V&=\psi_l(nx)\chi_l'(x)-\xi\psi_l'(nx)\chi_l(x),
\end{align}
where $\xi=n$ for TE and $1/n$ for TM. At $x=2.5$ we matched the transverse and axial stiffnesses by solving $\operatorname{Im}(H_i^A-H_i^B)=0$ for $i=x,z$. This gave $n_A\simeq1.745525868633481$ and $n_B\simeq2.783990685539207$, with Jacobian determinant $-3.45282$.

The contrast appears in the real parts, which give the recoil along each axis. Because the phases of B nearly coincide, we used unrounded roots in the extended-precision inversion and rounded only the entries below.
\[
\begin{array}{@{}r@{\quad}l@{\qquad}l@{}}
 & \multicolumn{1}{c@{\qquad}}{i=x} & \multicolumn{1}{c@{}}{i=z}\\
 \operatorname{Re}H_i^A & 0.309824476251 & 0.918903057233\\
 \operatorname{Re}H_i^B & 0.000377789925194 & 0.000631783868424\\
 \operatorname{Im}H_i^{A,B} & 0.0199713227705 & 0.0341124394221
\end{array}
\]
To recover the three phase factors from the two complex responses, set $Z_0'=7/15-H_z/2$, $T'=1-H_x-H_z/2$, $a'=21Z_0'/5$ and $b'=12(T'-9Z_0'/4)$. Eliminating TE4 and then TM3 gives $z_4=a'-g z_2$ and $z_{\rm TM3}=b'+h z_2$, where $g=24/25$ and $h=8/5$. Unit modulus for all three eigenvalues requires
\begin{equation}
 \begin{pmatrix}\operatorname{Re}a'&\operatorname{Im}a'\\
 \operatorname{Re}b'&\operatorname{Im}b'\end{pmatrix}
 \binom{\operatorname{Re}z_2}{\operatorname{Im}z_2}
 =\binom{(|a'|^2+g^2-1)/(2g)}{(1-|b'|^2-h^2)/(2h)} .
\end{equation}
The TE2 and TE4 constraints leave two possible phases for TE2, one at each intersection of $|z_2|=1$ and $|a'-gz_2|=1$. Only one intersection also gives unit modulus for TM3. At the other, the TM3 modulus differs from unity by 2.78 for A and $7.86\times10^{-5}$ for B.

In A the phases $(173.95,-9.95,10.65)$ degrees contribute $-0.08027,0.18512,-0.03079$ to $j$ in the order TE2, TE4, TM3. TE2 partly cancels the TE4 restoring force. Its eigenvalue lies near $-1$, accounting for 1.51957 of the recoil trace 1.538552.

In B the three phases $(-1.85,-2.33,-2.03)$ degrees reinforce one another in $j$. The recoil trace 0.00138736 lies just above the lower endpoint $j^2/(2+\sqrt{4-j^2})=0.00137151$. At equal power and frequency the diffusion trace ratio is 1108.975. The heating ratio includes a further factor $M_B/M_A$.

\begin{figure}
\includegraphics[width=\linewidth]{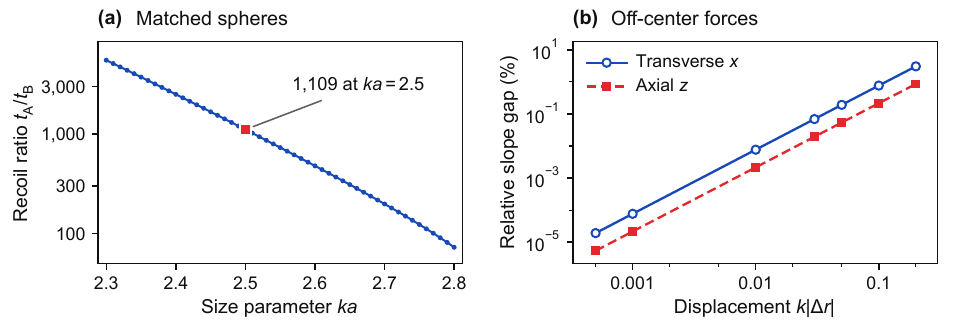}
\caption{\label{branch}Homogeneous spheres under the illumination of Fig.~2 of the Letter. (a) Diffusion trace ratio for 51 pairs of refractive indices matched separately at each size. The square marks $ka=2.5$. (b) At that size the difference between the two finite-displacement force slopes is plotted in magnitude as a percentage of the common central stiffness along each axis.}
\end{figure}

The stiffness match persists as the size changes if both indices are adjusted at each step of 0.01 in $ka$ [Fig.~\ref{branch}(a)]. Moving the spheres off center at $ka=2.5$ separates their force curves. At $h=0.1$ the slopes $-[f_i(h)-f_i(-h)]/(2h)$ differ by $0.769\%$ transversely and $0.216\%$ axially [Fig.~\ref{branch}(b)].

For the masked fields and translated outputs we used $(L,N_\theta,N_\varphi)=(7,14,31)$ and $(10,20,43)$ at $ka=2.5$, specifying multipole cutoff, Gauss nodes in $\cos\theta$ and uniform azimuths. For gradients and laboratory field derivatives we combined central differences at dimensionless steps 0.0005 and 0.001 with weights $4/3,-1/3$. The derivatives and six masks both reproduced the partial-wave traces to within $2\times10^{-13}$.

\section{Directional inference from static forces}

\subsection{What remains after projection}

Individual force records can give tighter bounds than the worst-case errors in Fig.~4(b) of the Letter. The fields $B_i d=y_i-x_i$ have Gram matrix $B$ and real inner products $U_{ij}/2$ with $y_j$. Since their orthogonal residuals are the negatives of those of $x_i$,
\begin{align}
 \mathcal D_\perp&=B-\tfrac14 UA^{-1}U^\top,\\
 w=\operatorname{tr}\mathcal D_\perp
 &=t-\operatorname{tr}\mathcal D_\parallel
 =1-\tfrac14\operatorname{tr}(UA^{-1}U^\top).
 \label{width}
\end{align}
The forces thus determine the total squared amplitude outside $\mathcal Y$. Using $\operatorname{tr}A=1$ and $\operatorname{tr}R=t$ gives
\begin{equation}
 t(1-t/4)-w=\tfrac14\|(R-tA)A^{-1/2}\|_F^2,\qquad
 0\le w\le t(1-t/4)\le1 .
 \label{limit}
\end{equation}
In particular $0\le t\le4$. The middle bound is saturated precisely at $R=tA$, and $w=1$ exactly at $U=0$. If $w=0$, positivity gives $\mathcal D=\mathcal D_\parallel$.

For a real symmetric weight $C$, let $C:X=\operatorname{tr}(C^\top X)$. The diagonal entries of $\mathcal D_\perp$ in the eigenbasis of $C$ are nonnegative and sum to $w$. If $\lambda_{\min}$ and $\lambda_{\max}$ are the smallest and largest eigenvalues of $C$, respectively, it follows that
\begin{align}
 C:\mathcal D&\in C:\mathcal D_\parallel+w[\lambda_{\min},\lambda_{\max}],\\
 \mathcal D_{nn}&\in[(\mathcal D_\parallel)_{nn},(\mathcal D_\parallel)_{nn}+w],\\
 |\mathcal D_{ij}-(\mathcal D_\parallel)_{ij}|&\le w/2\qquad(i\ne j).
 \label{intervals}
\end{align}
The last bound uses a weight with entries $1/2$ at $ij$ and $ji$ only. The midpoint error is at most $w(\lambda_{\max}-\lambda_{\min})/2$, with equality only if the residual range lies in an extremal eigenspace. For $t>0$, $w/t$ is the fraction of the interval $[0,t]$ left by projection, a ratio undefined at $t=0$ where the tensor vanishes. If the outgoing mean direction $m_0$ of the original beam is known, nonnegative directional variance further requires $B\succeq m_0m_0^\top$.

\subsection{Scattering ports and force protocols}

For the limits on inference, let $Ju(\mathbf s)=\overline{u(-\mathbf s)}$ and let $\Pi_L$ project onto all transverse vector spherical harmonics through order $L$, including both families and every azimuthal index. Then $J\Pi_L=\Pi_L J$, $J^2=I$ and $JK_iJ=-K_i$. We require
\begin{equation}
 S^\dagger S=SS^\dagger=I,\qquad JSJ=S^\dagger,\qquad
 S-I=\Pi_{L_c}(S-I)\Pi_{L_c}
 \label{class}
\end{equation}
for some finite cutoff $L_c$ that may vary from port to port. On a vacuum sphere surrounding the object, we normalize the channels to power flux. Unitarity excludes net absorption, $JSJ=S^\dagger$ expresses reciprocity and propagation is free outside the selected shells. The lower bounds allow spatially nonlocal boundaries and impose no common cutoff, geometry, material model or bandwidth.

A deterministic protocol selects a positive trace-class probe $G_a$ and reads the force vector $\mathbf f(G_a)$ or a specified projection at fixed position and orientation. Previous exact readings may guide both the choice of probes and the decision to stop, subject to a uniform finite budget over all ports. For a known target mode $d$ nonzero on a set of positive solid angle, the estimator may be any function of these static force readings and the specified traces alone. We take the supremum of the absolute error over the corresponding nonempty port class, then the infimum over all such protocols.

\subsection{The estimator at fixed trace}

Suppose we know the total recoil $0<t<4$ and wish to estimate how much lies along a chosen axis. With $\gamma=1-t/2$ and $q=1-\gamma^2=t(1-t/4)$, the three residual amplitudes $x_i-ty_i/2$ have real Gram matrix
\begin{align}
 W&=\mathcal D-\tfrac t2\operatorname{sym}R+(t^2/4)A
 =\mathcal D_\perp+\tfrac14(R-tA)A^{-1}(R-tA)^\top ,\\
 W&\succeq0,\qquad \operatorname{tr}W=q .
\end{align}
Thus $C:W$ lies between $q\lambda_{\min}$ and $q\lambda_{\max}$. Taking the midpoint gives the estimate
\begin{equation}
 \widehat d_C=(t/2)C:R-(t^2/4)C:A+q(\lambda_{\max}+\lambda_{\min})/2
 \label{est}
\end{equation}
with absolute error at most $q(\lambda_{\max}-\lambda_{\min})/2$. In an eigenbasis of $C$, the masks $(1\pm n\cdot\mathbf s)/2$ give the response along each eigenvector $n$ as twice the normalized force difference along $n$. The eigenvalue-weighted sum of these responses gives $C:R$. Adding a multiple of the identity to $C$ shifts the estimate and target equally.

\subsection{Using the two traces together}

Knowing $j$ fixes the imaginary part of the projection coefficient as well. For a feasible pair $(t,j)$, write $\alpha=(t-ij)/2$ and $\delta=t-|\alpha|^2=q-j^2/4$. By Eq.~(\ref{disk}), $\delta$ is the squared norm of $x-\alpha y$. Using Eq.~(\ref{quadratures}) to form the real Gram matrix of its three components gives
\begin{equation}
 W_\alpha=\mathcal D-\tfrac12\operatorname{sym}(tR+j\mathcal J)+|\alpha|^2 A
 \succeq0,\qquad \operatorname{tr}W_\alpha=\delta .
 \label{complexgram}
\end{equation}
The cross term involves $\operatorname{Re}[\alpha(R_{il}+i\mathcal J_{il})]$. To compare with the full record, use the projection $L=(RA^{-1}R^\top+\mathcal J A^{-1}\mathcal J^\top)/4$ in Eq.~(\ref{joint}). In the real spans of $y_l$ and $i y_l$, subtracting $\alpha y_i$ removes the coefficients $t/2$ and $-j/2$, respectively. The remaining projections give
\begin{equation}
 \begin{aligned}
 W_\alpha=\mathcal D-L &{}+\tfrac14(R-tA)A^{-1}(R-tA)^\top\\
 &{}+\tfrac14(\mathcal J-jA)A^{-1}(\mathcal J-jA)^\top .
 \end{aligned}
 \label{squares}
\end{equation}
The two squares account for the gap between $\delta$ and $\operatorname{tr}(\mathcal D-L)$, which closes exactly when $R=tA$ and $\mathcal J=jA$. Thus $w_{RJ}=t-\operatorname{tr}L$ lies between zero and $\delta$. Since $\mathcal D-L\succeq0$, the interval $[L_{nn},L_{nn}+w_{RJ}]$ contains $\mathcal D_{nn}$ and can be narrower than the interval from the two traces alone.

In any orthonormal basis the diagonal entries of $W_\alpha$ are nonnegative and sum to $\delta$. Replacing $C:W_\alpha$ by the midpoint of its spectral interval gives
\begin{equation}
 \widehat d_C=\tfrac12 C:(tR+j\mathcal J)-|\alpha|^2 C:A
        +\tfrac{\delta}{2}(\lambda_{\max}+\lambda_{\min}).
 \label{complexest}
\end{equation}
The absolute error is at most $\delta(\lambda_{\max}-\lambda_{\min})/2$ for any beam and weight $C$. The three axial midpoints sum to $t+\delta/2$, so inside the disk they cannot be the diagonal of one tensor with trace $t$. Shifting $C$ by $c_0 I$ shifts the estimate and the target equally by $c_0t$. Subtracting the middle eigenvalue times $I$ therefore leaves at most two orthogonal directions to measure, or none for a scalar weight. Any orthonormal basis in a degenerate eigenspace suffices.

For a unit vector $n$, set $K_n=n\cdot K$, $u_\pm=(I\pm\xi K_n)d/2$, $|\xi|=1$, and $f_i^\pm=f_i(u_\pm u_\pm^\dagger)$. The amplitude transmission is at most $(1+|n\cdot\mathbf s|)/2$. Expanding the two forces gives
\begin{equation}
 2(f_i^+-f_i^-)=2\operatorname{Re}[\xi\langle x_i,K_n d\rangle]
   =\operatorname{Re}[\xi (R+i\mathcal J)n]_i .
 \label{tilt}
\end{equation}
Along Cartesian axis $l$ the choice $\xi=1$ gives $R_{il}=2(f_i^+-f_i^-)$. Shifting only the directional term by a quarter cycle ($\xi=i$) gives the other quadrature with the opposite sign in the difference, $\mathcal J_{il}=2(f_i^--f_i^+)$. Indeed, for $L_l^-=-i[K_l,P]$, $\operatorname{Tr}(Q_iL_l^-)=-i\langle d,[Q_i,K_l]d\rangle=\mathcal J_{il}$. Measuring the full force vector for three real pairs and three complex pairs gives $R,\mathcal J$ and both traces at one position. These 12 fixed settings suffice to evaluate Eq.~(\ref{complexest}) for any $C$ chosen after the measurements, without an additional tilted pair.

Given both traces, a single tilted pair with $\xi=\alpha/|\alpha|$ suffices for one axis whenever $\alpha\ne0$, since $2|\alpha|(f_n^+-f_n^-)=(tR_{nn}+j\mathcal J_{nn})/2$. At $\alpha=0$, positivity and $t=0$ already imply $\mathcal D=0$.

\section{Realizing a common force record}

To see why no allowed protocol can lower the worst-case error, we construct scatterers with identical measured forces whose outgoing second moments approach different limits. We fix $t$ alone first, then both traces as in Eq.~(12) of the Letter.

Fix $\gamma\in(-1,1)$, a finite family of Hermitian trace-class operators $H_k$ linearly independent over the reals, a real symmetric positive semidefinite matrix $M$ of trace one and $\epsilon>0$. For each real array $z=(z_{ik})$ in a sufficiently small open ball about zero, there is a port in the class of Eq.~(\ref{class}) satisfying
\begin{equation}
 \operatorname{Tr}[H_k(B_i-\gamma K_i)]=z_{ik},\qquad
 \|B-\gamma^2 A-(1-\gamma^2)M\|<\epsilon .
 \label{moment}
\end{equation}
The radius may depend on the fixed data, and we use the operator norm unless indicated otherwise. To enforce the first equality, we reserve a fraction of the power to compensate for the probe tails when extending an isometry on low incident multipoles to a reciprocal port.

\subsection{Chords and conditional moments}

The key is that many distributions of outgoing directions have the same mean. With a fraction $0<\eta<1-|\gamma|$ held in reserve, the remaining power must supply a mean direction $\gamma'\mathbf s$ for each incident direction $\mathbf s$, where $\gamma'=\gamma/(1-\eta)$. We choose $\eta$ small enough that $\eta+|\gamma'^2-\gamma^2|<\epsilon/3$. For a unit eigenvector $v$ of $M$, the chord $\mathbf r=\gamma'\mathbf s+\ell v$ meets the unit sphere at
\begin{equation}
 \ell_\pm=-\gamma'(\mathbf s\cdot v)\pm
 \sqrt{\gamma'^2(\mathbf s\cdot v)^2+1-\gamma'^2} .
\end{equation}
Since the roots have opposite signs, the probabilities $p_\pm=\mp\ell_\mp/(\ell_+-\ell_-)$ give $\ell$ zero mean and second moment $-\ell_+\ell_-=1-\gamma'^2$. Mixing the chords with the eigenvalues of $M$ as weights gives the conditional moments
\begin{equation}
 \mathbb E(\mathbf r|\mathbf s)=\gamma'\mathbf s,\qquad
 \mathbb E(\mathbf r\mathbf r^\top|\mathbf s)=
 \gamma'^2\mathbf s\mathbf s^\top+(1-\gamma'^2)M .
\end{equation}
For coherent superpositions of incident directions, these probabilities must enter through operators acting on the field amplitudes.

\subsection{Separated bands of multipoles}

A packet of azimuthal harmonics can have a prescribed first moment and a second moment arbitrarily close to that of a single ray as the mean approaches unit length. For $1\le r\le N$ choose $a_r=[2/(N+1)]^{1/2}\sin[\pi r/(N+1)]$, so $\sum_r a_r^2=1$. Multiplying the sine recurrence for $a_{r-1}+a_{r+1}$ by $a_r$ and summing with zero endpoints gives $\sum_{r<N}a_ra_{r+1}=\cos[\pi/(N+1)]$. Hence
\begin{equation}
 b_l=2\sum_{r=1}^{N-1}\kappa_{l+r-1}a_ra_{r+1}
 \ge 2\kappa_l\cos[\pi/(N+1)] .
\end{equation}
For any $0<b<1$, choose a finite $N$ for which the cosine exceeds $b$. Since $\kappa_l$ increases to $1/2$, all sufficiently large starting orders then give $b_l\ge b$. For $\sigma=\pm1$ set
\begin{equation}
 h_{l,v,\sigma}=\sum_{r=1}^N a_r(\sigma e^{i\phi_l})^{r-1}m_{l+r-1}^{(v)},
 \qquad \cos\phi_l=b/b_l .
\end{equation}
The factor $\sigma\cos\phi_l$ from neighboring coefficients sets the first moment of each normalized packet to exactly $\sigma bv$. Rotational symmetry gives its second moment as $\beta vv^\top+(1-\beta)(I-vv^\top)/2$, with $\beta=\langle K_v^2\rangle\ge b^2$, so its distance from $vv^\top$ in operator norm is at most $1-b^2$.

As a vector under rotations, multiplication by $s_i$ couples order $l$ only to $l-1,l,l+1$, even when the two transverse families mix. Two multiplications can therefore change the order by at most two. Since rotations preserve order, separating starting orders by at least $N+2$ keeps occupied orders at least three apart across packets, eliminating every cross term through second degree.

Let $E=\Pi_L\mathcal H$ for a cutoff $L$ to be chosen below, and write $D^E$ for compression to $E$. Mapping each vector of an orthonormal basis of $E$ to a separate high-order packet of mean $bv$ gives an isometry $Y_v$ satisfying, for every unit $u$,
\begin{equation}
 Y_v^\dagger K_iY_v=bv_i I_E,\qquad
 \|Y_v^\dagger K_u^2Y_v-(u\cdot v)^2 I_E\|\le1-b^2 .
\end{equation}
We use distinct bands even for repeated directions and reserve enough shells between $E$ and the packets for the copy of $E$ needed in the reciprocal extension.

\subsection{Compression and control of the first moments}

Partition the output sphere into finitely many measurable cells of diameter at most $h_0$, with representative $r_l$ and conditional probability $p_l(\mathbf s)$ for each cell. The compressed multiplication operators $F_l=p_l(K)^E$ are positive and sum to $I_E$. For the isometries $Y_l$ associated with $r_l$, orthogonality of the bands makes $V_0=\sum_l Y_l\sqrt{F_l}$ an isometry, $V_0^\dagger V_0=I_E$. Writing
$L_a(u)=a^2(K_u^2)^E+(1-a^2)(u^\top M u) I_E$ we have
\begin{align}
 \|V_0^\dagger K_u V_0-\gamma' K_u^E\|&\le e_1=h_0+1-b,\\
 \|V_0^\dagger K_u^2 V_0-L_{\gamma'}(u)\|&\le e_2=2h_0+1-b^2 .
\end{align}
Replacing $\mathbf r$ by $r_l$ changes the projected coordinate by at most $h_0$ and its square by at most $2h_0$, bounds that survive compression. For a packet error $D_l$ bounded between $\pm cI_E$, the contribution $\sqrt{F_l}D_l\sqrt{F_l}$ lies between $\pm cF_l$. Thus even for noncommuting $F_l$ the packet errors sum to at most $1-b$ and $1-b^2$, respectively. Compressing the second moment as $(K_u^2)^E$ retains the term $\Pi_L K_u(I-\Pi_L)K_u\Pi_L|_E$ absent from $(K_u^E)^2$.

We choose $b$ close to one and $h_0$ small enough that $e_2<\epsilon/3$ and $e_1<b\eta/12$. For any trace-class $H$,
$\delta_H(L)=\|H-\Pi_L H\Pi_L\|_1\to0$ by finite-rank approximation and strong convergence on each vector in the finite sum. Taking $P$ as the sole constraint if the family is empty, we obtain convergence of the compressed real Gram matrix $\operatorname{Tr}(H_k^E H_l^E)$ to the positive definite full Gram matrix. Its inverse at a sufficiently large fixed cutoff $L_0$ gives Hermitian duals $Z_k$ supported through $L_0$ with $\operatorname{Tr}(H_l Z_k)=\delta_{lk}$. Extending these duals by zero for every $L\ge L_0$, we set
\begin{equation}
 X_i(y)=\sum_k y_{ik}Z_k,\qquad
 \rho_*=\frac{b\eta}{12(\sum_k\|Z_k\|^2)^{1/2}} .
\end{equation}
Because the duals are fixed, the real ball $\|y\|_2\le\rho_*$ on which $\|X_i\|\le b\eta/12$ for each axis has the same radius at every larger cutoff.

The reserved power now cancels the first-moment error $D_i^0=V_0^\dagger K_iV_0-\gamma'K_i^E$ and supplies the perturbation. With six further isometries $Y_{i\pm}$ of means $\pm b\hat e_i$ along the Cartesian axes, define
\begin{align}
 F_{i\pm}&=I_E/6\pm [X_i(y)-(1-\eta)D_i^0]/(2b\eta),\\
 V_1&=\sum_{i,\pm}Y_{i\pm}\sqrt{F_{i\pm}},\qquad
 V_y=\sqrt{1-\eta}\,V_0+\sqrt\eta\, V_1 .
\end{align}
The six operators $F_{i\pm}$ sum to $I_E$ and each is at least $I_E/12$, so band separation makes both $V_1,V_y$ continuous families of isometries in $y$ and gives
\begin{equation}
 V_y^\dagger K_i V_y=(1-\eta)(\gamma'K_i^E+D_i^0)+\eta b(F_{i+}-F_{i-})
 =\gamma K_i^E+X_i(y).
\end{equation}
The second moment differs from $L_\gamma(u)$ by at most $e_2+\eta+|\gamma'^2-\gamma^2|$. The last two terms follow since $V_1^\dagger K_u^2 V_1$ and $L_{\gamma'}(u)$ are positive contractions, as are $(K_u^2)^E$ and $(u^\top M u) I_E$.

\subsection{Reciprocal extension and exact cancellation of the tails}

The reserved shells accommodate a $J$-invariant copy $E_0$ of $E$. Real orthogonalization of the $J$-real and $J$-imaginary parts gives both spaces orthonormal bases fixed by $J$, hence an isometry $R_0:E\to E_0$ intertwining $J$. Exchanging $E$ and $E_0$ via this identification and fixing their orthogonal complement defines $S_0$ with $JS_0J=S_0=S_0^\dagger$. Set
\begin{align}
 U_y&=I-R_0R_0^\dagger-V_yV_y^\dagger+V_yR_0^\dagger+R_0V_y^\dagger,\\
 S_y&=U_y S_0(JU_y^\dagger J).
\end{align}
The self-adjoint unitary $U_y$ exchanges the two orthogonal ranges and fixes $E$. Since $JE=E$, the rightmost factor in $S_y$ also fixes $E$. Thus $S_y|_E=V_y$ and $JS_yJ=(JU_yJ)S_0^\dagger U_y^\dagger=S_y^\dagger$. The unitary factors vary continuously with $y$ and act trivially outside finitely many complete shells because $J$ preserves order.

Trace duality bounds the error in the compressed first moments, including both off-diagonal blocks across the cutoff, by
\begin{equation}
 \operatorname{Tr}[H_k(S_y^\dagger K_iS_y-\gamma K_i)]=y_{ik}+e_{ik}(y),
 \qquad |e_{ik}|\le(1+|\gamma|)\delta_{H_k}(L).
\end{equation}
Choose $L\ge L_0$ so that $(1+|\gamma|)(3\sum_k\delta_{H_k}(L)^2)^{1/2}<\rho_*/2$ and $\delta_P(L)<\epsilon/3$, then allocate the packets for this $L$. For $\|z\|_2\le\rho_*/2$ the continuous map $y\mapsto z-e(y)$ sends the closed ball of radius $\rho_*$ into itself. Brouwer's theorem gives a fixed point at which all first moments are exact, even for infinite-rank probes.

With $q=1-\gamma^2$, the operator $D_u=S_y^\dagger K_u^2 S_y-\gamma^2 K_u^2-q(u^\top M u)I$ is the difference of two positive contractions for every unit $u$, so $\|D_u\|\le1$. Splitting $P$ at the same cutoff gives
\begin{equation}
 |\operatorname{Tr}(P D_u)|
 \le\delta_P(L)+\operatorname{Tr}(\Pi_L P\Pi_L)(e_2+\eta+|\gamma'^2-\gamma^2|)<\epsilon .
\end{equation}
Taking the supremum over $u$ proves Eq.~(\ref{moment}), with a ball of admissible perturbations that may shrink as $|\gamma|$ approaches one.

\subsection{The stopping record and minimax error}

Consider the record in which each probe $G$ returns $(t/2)\operatorname{Tr}(G\mathbf K)$ or the requested projection. For any finite prefix, apply Eq.~(\ref{moment}) at $z=0$ to a basis of the real span of its probes and $T_x,T_y,T_z$. A single port then reproduces the prefix with $R_{ij}=(1-\gamma)\operatorname{Tr}(T_jK_i)=tA_{ij}$, fixing the trace exactly before any limit. The protocol is deterministic, so this port induces the same choices throughout the prefix. Even a discontinuous stopping rule must therefore stop within the uniform budget, since any longer prefix would violate it on the corresponding port.

For the stopped record, let $\Omega_*$ consist of ports satisfying all the zero-perturbation constraints above, including those on unmeasured projections. On this subset $\mathcal D=(t-1)A+B$, and Eq.~(\ref{moment}) lets $B$ approach $\gamma^2 A+q M$ for every allowed $M$. Conversely, $W=\mathcal D-(t^2/4)A$ is positive semidefinite with trace $q$. Together these inclusions give
\begin{equation}
 \overline{\{\mathcal D(S):S\in\Omega_*\}}=
 (t^2/4)A+q\{M=M^\top\succeq0:\operatorname{tr}M=1\}.
 \label{range}
\end{equation}
If the readings already imply $\operatorname{sym}R=tA$, the same argument using $W$ gives this closure for all ports with that record. At $t=2$ the tensors in the closure take the form $A+M$, with singular $M=B$ occurring only as limits because a normalized square-integrable output has support of positive solid angle.

Taking $M$ in turn to be the projector onto a lowest and a highest eigenvector of $C$ gives limiting values separated by $q(\lambda_{\max}-\lambda_{\min})$. Since the readings coincide, the supremum error of any estimate is at least half this separation. Together with Eq.~(\ref{est}) this gives
\begin{equation}
 \inf_{\mathcal P}\ \sup_{S:\operatorname{tr}\mathcal D=t}
 \left|\widehat d_C(\mathcal P,S)-C:\mathcal D(S)\right|
 =\tfrac12 t(1-t/4)(\lambda_{\max}-\lambda_{\min}) .
\end{equation}
For one direction the error divided by $t$ tends to $1/2$ as $t\to0^+$, a limit concerning only the impulse on $d$. The tensor vanishes at $t=0$, and at $t=4$, if attainable, $W=0$ gives $x_i=2y_i$ and $\mathcal D=4A$.

\subsection{A common record at fixed recoil and stiffness traces}

To prescribe the stiffness as well, we use the incident mode $d=m_3^{(z)}$ of Fig.~2 of the Letter. For an interior point of the disk, set
\begin{equation}
 1-\alpha=\bar z=\varrho e^{i\theta},\qquad
 U_\theta=I+(e^{i\theta}-1)P,\qquad B_i^\star=\varrho U_\theta^\dagger K_i U_\theta .
 \label{phaseop}
\end{equation}
Here $0\le\varrho<1$ and $\delta=1-\varrho^2$, with $\theta=0$ at $\varrho=0$. The vanishing incident mean direction gives $U_\theta y_i=y_i$ and $B_i^\star d=(1-\alpha)y_i$. We assign each probe the force $\operatorname{Tr}[G(K_i-B_i^\star)]$ or its requested projection. Only these first moments are prescribed, since $\sum_i(B_i^\star)^2=\varrho^2 I$ precludes realizing all three operators as the full outgoing momentum operators.

For each finite prefix, let $H_k$ be a basis of the real span of its probes, $P$ and all $T_l,L_l^-$. If the trace pairing of $B_i-B_i^\star$ with each basis element vanishes, the port reproduces the entire prefix and satisfies
\begin{equation}
  \mathbf f(P)=0,\qquad R+i\mathcal J=2\bar\alpha A=(t+ij)A .
 \label{fixedresponses}
\end{equation}
The conjugate reflects the antilinearity of the inner product in its first argument. The outgoing second moment remains free to vary even if we constrain every force component, including unmeasured ones.

For $M$ as in Eq.~(\ref{moment}) and $\epsilon>0$, repeat the chord and packet construction with $\gamma=\varrho$, reserving the fraction $\eta$ and using the conditional mean $\varrho'\mathbf s=\varrho\mathbf s/(1-\eta)$. With the cell diameter and $b$ chosen to satisfy the same two error bounds, construct duals at a sufficiently large fixed cutoff $L_0\ge3$ for the rotated probes,
\begin{equation}
 \widetilde H_k=U_\theta H_k U_\theta^\dagger,\qquad
 \operatorname{Tr}(\widetilde H_l Z_k)=\delta_{lk}.
\end{equation}
Unitary conjugation preserves trace class and linear independence, so the same fixed-dual construction keeps $\rho_*$ independent of $L$. For every $L\ge L_0$, $d\in E$ and $U_\theta$ commutes with $\Pi_L$. The six corrections give $V_y^\dagger K_iV_y=\varrho K_i^E+X_i(y)$.

We impose the phase before the reciprocal extension because right multiplication by $U_\theta$ afterwards need not preserve reciprocity. Replacing $V_y$ by $\widehat V_y=V_y U_\theta|_E$ in the construction of $U_y$ and $S_y$ preserves the range and continuity in $y$, giving $S_y|_E=\widehat V_y$ and $JS_yJ=S_y^\dagger$. For $D_i^\star=S_y^\dagger K_i S_y-B_i^\star$ we obtain
\begin{align}
 (D_i^\star)^E&=(U_\theta^\dagger X_i(y) U_\theta)|_E,\nonumber\\
 \operatorname{Tr}(H_k D_i^\star)
 &=\operatorname{Tr}(\widetilde H_k X_i(y))+e_{ik}(y)
 =y_{ik}+e_{ik}(y),\\
 |e_{ik}(y)|&\le (1+\varrho)\|H_k-\Pi_L H_k\Pi_L\|_1 .
\end{align}
Including both off-diagonal blocks in the tail, we choose $L$ so that $(1+\varrho)(3\sum_k\delta_{H_k}(L)^2)^{1/2}<\rho_*/2$ before allocating the bands. The continuous map $y\mapsto-e(y)$ then takes the closed ball into itself, so its fixed point realizes every prescribed first moment exactly, even for infinite-rank probes. Equation~(\ref{fixedresponses}) therefore fixes both traces before we take any limit in $\epsilon$.

In the second moment for the original input, the phase in $S_y d=e^{i\theta}V_y d$ cancels, giving uniformly for unit $u$
\begin{equation}
 |u^\top(B-\varrho^2 A-\delta M)u|
 \le e_2+\eta+|\varrho'^2-\varrho^2|<\epsilon .
\end{equation}
Thus the output $Sd$ can vary even at fixed forces, unlike the common central output of the transparent pair in Fig.~2.

Since some port realizes each finite prefix, a deterministic protocol must stop within its uniform budget on this record even if its stopping rule is discontinuous. Let $\Omega_{t,j}^*$ consist of ports satisfying all the pairings for the stopped record. On this subset $\mathcal D=(t-1)A+B$, so $t-1+\varrho^2=|\alpha|^2$ makes every tensor on the right below a limit. Conversely, $W_\alpha=\mathcal D-|\alpha|^2A$ is positive semidefinite with trace $\delta$ on this subset, and the right side is closed. Hence
\begin{equation}
 \overline{\{\mathcal D(S):S\in\Omega_{t,j}^*\}}
 =|\alpha|^2 A+\delta\{M=M^\top\succeq0:\operatorname{tr}M=1\}.
 \label{complexrange}
\end{equation}
Since all these ports share a record, choosing $M$ to project onto either extremal eigenvector of $C$ gives two limits separated by $\delta(\lambda_{\max}-\lambda_{\min})$ with the same estimate. Even if neither limit is attained, the worst-case error is at least half this separation. Together with Eq.~(\ref{complexest}) this gives
\begin{equation}
 \inf_{\mathcal P}\ \sup_{S:\operatorname{tr}\mathcal D=t,\,\operatorname{tr}\mathcal J=j}
 |\widehat d_C(\mathcal P,S)-C:\mathcal D(S)|
 =\tfrac12(\lambda_{\max}-\lambda_{\min})[t-(t^2+j^2)/4] .
 \label{dualrisk}
\end{equation}
The same lower bound applies when the protocol knows that $\mathbf f(P)=0$ and $\mathcal J=jA$, conditions that imply positive static stiffness for $j>0$.

On the circle, Eq.~(\ref{disk}) forces $\mathcal D=tA$, and the common-phase ports realize every boundary point, including both ends of the $j=1$ chord. At the center, Eq.~(\ref{complexrange}) gives tensors of the form $A+M$. The risk is even in $j$ and, at fixed $t$, largest at $j=0$. For $j=0$ and $t>2$, the phase in Eq.~(\ref{phaseop}) is $\pi$, whereas the earlier signed contraction is negative. The constructions can differ on $d^\perp$ but yield the same minimax error, so this subclass already gives the fixed-$t$ lower bound for the beam of Fig.~2. The signed construction also covers inputs with nonzero mean direction.

For the incident multipole of Fig.~2 we thus have
\[
 \mathcal E_t(C)=\sup_{j:\,(t-2)^2+j^2\le4}\mathcal E_{t,j}(C)
 =\mathcal E_{t,0}(C)=\tfrac12(\lambda_{\max}-\lambda_{\min})t(1-t/4).
\]
For one axis and $t>0$, $\mathcal E_{t,j}/t=(1-t/4-j^2/(4t))/2$ tends to $1/2$ in the weak-recoil limit along $j=0$ and vanishes on the circle. Evaluating $\delta$ as a partial-wave sum avoids cancellation near the circle and gives $0.9453954$ for A and $1.58436\times10^{-5}$ for B. Over the classes of ports with the respective trace pairs $(t,j)$, the single-axis errors are $30.72\%$ and $0.571\%$ of $t$. Specifying $t$ alone admits the $j=0$ cases as well, raising the errors to $30.77\%$ and $49.98\%$, respectively. If the scatterer is known to be a homogeneous sphere, the incident eigenmode instead gives $B=A$ and $\mathcal D=\operatorname{sym}R$ directly.

\subsection{Unknown trace and the role of the budget}

When the trace is unknown, replacing $C:B$ in Eq.~(\ref{identity}) by the midpoint of its range gives the estimate $C:R-C:A+(\lambda_{\max}+\lambda_{\min})/2$. The subclass $t=2$ supplies a matching lower bound, so the global minimax error is half the spectral range. In each case the infimum runs over protocols with any uniform finite budget.

Without a uniform budget, exact equality tests permit full reconstruction. After measuring the trace, we probe $d\pm u$ and $d\pm i u$ over all incident directions with known rescalings for each successive harmonic $u$. The polarization identity recovers the coefficients $\langle u,Q_i d\rangle$. Once their squared moduli sum to the trace over all measured modes and three axes, positivity forces every omitted term to vanish. For $H=S-I$, the range of $Q_i=-H^\dagger K_i-K_iH-H^\dagger K_iH$ extends at most one shell beyond the support of $H$, so the procedure terminates for each port separately. Thus some protocol distinguishes any two ports with different recoil tensors.

\section{Coherence rank and passive pupil masks}

\subsection{Three operator identities for the trace}

The three interference terms in the recoil trace set the minimum number of probes in Eq.~(13) of the Letter. To see why, consider the common record of Eq.~(\ref{moment}) at $\gamma=0$, for which all measured outgoing first moments vanish. The unknown sum in Eq.~(\ref{identity}) is the value of a real linear functional on $\tau=(T_x,T_y,T_z)$. In three copies of the finite real span of the $G_a$ and $T_i$ on the stopped path, a vector measurement probes $e_i\otimes G_a$ for $i=x,y,z$, whereas a scalar projection probes $n_a\otimes G_a$. If $\tau$ lies outside the real span of the measured operators, a separating functional vanishes on them but not on $\tau$~\cite{heinosaari2013}. Scaling its dual coordinates $z$ so that both signs lie in the joint ball gives two ports with different traces $2\mp z(\tau)$. Since their readings agree at each step, even an adaptive protocol follows the same path by induction and returns the same estimate. Exact recovery therefore requires
\begin{equation}
 T_i=\sum_{a=1}^n c_{ia}G_a,\qquad c_{ia}\in\mathbb R .
 \label{span}
\end{equation}
A single projection per setting further requires $c_{ia}=\lambda_a n_{ai}$ with one real weight $\lambda_a$ per setting. For fixed probes these conditions also suffice by Eq.~(\ref{identity}).

The four fields $d,K_x d,K_y d,K_z d$ are linearly independent over the complex numbers. Indeed, at least one of the real and imaginary parts of a nonzero linear combination of $1,s_x,s_y,s_z$ vanishes at most on a circle or a point, whereas $d$ has support of positive solid angle. The three vectors $w_i=(I-P)K_i d$ are therefore independent. In the decomposition $\mathbb C d\oplus d^\perp$,
\begin{equation}
 G_a=\begin{pmatrix} g_a&b_a^\dagger\\ b_a&H_a\end{pmatrix},
 \qquad T_i=\begin{pmatrix}2\langle d,K_i d\rangle&w_i^\dagger\\w_i&0\end{pmatrix}.
 \label{probe-blocks}
\end{equation}
The upper-left entry of $T_i$ in Eq.~(\ref{probe-blocks}) accounts for the incident mean momentum even under one-sided illumination. If the $H_a$ span a real space of dimension $m$, the lower-right blocks put all three coefficient rows in the kernel of $c\mapsto\sum c_a H_a$. As $c\mapsto\sum c_ab_a$ maps the rows to the independent vectors $w_i$, this kernel has dimension at least three, giving $n\ge3+m$.

Positivity gives $|\langle v,b_a\rangle|^2\le g_a\langle v,H_a v\rangle$ for $v\perp d$, so $b_a\perp\ker H_a$. For probes of rank at most $r<\infty$, this puts $b_a$ in the range of $H_a$. Choosing $m$ of the $H_a$ as a basis preserves the rank bound. Since every other block is a linear combination of these, the sum of the basis ranges contains every $b_a$ and hence all three $w_i$, requiring $mr\ge3$. Even for general trace-class probes, $m=0$ would force every $b_a$ to vanish, so at least four settings are necessary.

If the only allowed projections are along Cartesian axes, each $T_i$ requires readings along its own axis. Its compression to the span of $d,w_i/\|w_i\|$ has determinant $-\|w_i\|^2$, ruling out any real multiple of a single positive matrix. The two complementary masks per axis in Eq.~(4) of the Letter thus attain the minimum.

\subsection{Attaining the bound}

To measure several Cartesian components together, partition the axes into orthogonal blocks of dimension at most the rank cap $r$. In each block $\mathcal I$ of dimension $q\le r$, choose the $q+1$ unit vertices $n_a$ of a regular simplex. Their Gram matrix has unit diagonal and off-diagonal entries $-1/q$. Thus $\sum n_a=0$ and $\sum n_an_a^\top=(q+1)P_{\mathcal I}^{\rm ax}/q$, where $P_{\mathcal I}^{\rm ax}$ projects onto the block. The probe
\begin{equation}
 G_a=\frac14\sum_{i\in\mathcal I}(K_i+n_{ai}I)P(K_i+n_{ai}I)
 =\frac14\left[P+\sum_{i\in\mathcal I}(K_i P K_i+n_{ai}T_i)\right]
 \label{simplex}
\end{equation}
has rank $q$ because projecting its generating fields orthogonally to $d$ leaves $q$ independent vectors. The two simplex identities give $4q\sum_a n_{ai}G_a/(q+1)=T_i$ for $i\in\mathcal I$. One force projection along each vertex direction, with weight $4q/(q+1)$, therefore suffices for the block. The partitions $1+1+1$, $2+1$, and $3$ attain the minimum of $3+\lceil3/r\rceil$ settings for $r=1,2,$ and $r\ge3$, respectively.

For $q=1$ the two vertices give complementary amplitude masks. For $q=2,3$ we realize each vertex $n$ with an equal incoherent mixture of $q$ fields $m_h d$. Choosing $q$ unit simplex vectors $e_h$ within the block perpendicular to $n$ gives the masks
\begin{equation}
 m_h(\mathbf s)=\tfrac12[1+n\cdot\mathbf s+i\sqrt{q-1}\,e_h\cdot\mathbf s].
\end{equation}
Since $\sum_h e_h=0$ and $\sum_h e_h e_h^\top=q(P_{\mathcal I}^{\rm ax}-nn^\top)/(q-1)$, the two-point kernel satisfies
\begin{equation}
 \frac1q\sum_h m_h(\mathbf s)m_h(\mathbf s')^*
 =\tfrac14[1+n\cdot(\mathbf s+\mathbf s')+\mathbf s^\top P_{\mathcal I}^{\rm ax}\mathbf s'] .
 \label{mask-kernel}
\end{equation}
Multiplying by $d(\mathbf s)d(\mathbf s')^\dagger$ recovers all the coherences in Eq.~(\ref{simplex}). To check passivity, set $u=n\cdot\mathbf s$. The bound $4|m_h|^2\le(1+u)^2+(q-1)(1-u^2)$ has right-hand side $2+2u$ for $q=2$ and $4-(1-u)^2$ for $q=3$, neither of which exceeds four. Equal exposure times at fixed position realize the same force as the mixture, whereas phase-locked addition introduces cross terms and yields a pure probe.

The six, five and four settings in Fig.~4(a) of the Letter use 6, 8 and 12 pure fields, respectively. At rank two, each vertex of the triangle uses two fields and each axial endpoint uses one.

\subsection{Four pure probes in the limit of weak modulation}

These minima apply to exact recovery. To approximate the trace with four pure settings, use $G_0=P$ and the three passive rank-one probes $G_i=(I+\epsilon K_i)P(I+\epsilon K_i)/(1+\epsilon)^2$, with $0<\epsilon<1$. Expanding the outer products gives
\begin{equation}
 \widehat t_\epsilon=\frac{(1+\epsilon)^2\sum_i f_i(G_i)-\sum_i f_i(P)}{\epsilon},
 \qquad
 \widehat t_\epsilon-t=\epsilon\sum_i\langle y_i,Q_i y_i\rangle .
\end{equation}
The second sum is $\sqrt3$ times the unmodulated force projected along $(1,1,1)/\sqrt3$. Since $\|Q_i\|\le2$ and $\sum_i\|y_i\|^2=1$, the absolute error is at most $2\epsilon$ for every port. With exact readings, four pure probes can thus approach zero worst-case error arbitrarily closely, although the six-setting bound prevents them from attaining it. For independent white readout noise with variance $v_f/(T\tau_a)$ per normalized projection and fixed positive time fractions $\tau_a$, the estimate has variance
\begin{equation}
 \frac{v_f}{T\epsilon^2}\left[\frac{3}{\tau_0}
       +(1+\epsilon)^4\sum_{i=1}^3\frac{1}{\tau_i}\right].
\end{equation}
Weak modulation therefore amplifies the readout variance as $\epsilon^{-2}$. In Eq.~(\ref{simplex}) the quadratic term is common to all vertices of a block and cancels even at finite modulation.

\section{Tetrahedral tensor reconstruction and time reversal}\label{sec:tetra}

Averaging three fields incoherently at each tetrahedral vertex gives four force vectors $\mathbf f_a$ at a fixed position [Fig.~4(a) of the Letter]. Together they determine $R$. Measuring both quadratures by Eq.~(\ref{tilt}) uses a different set of 12 force vectors, each recorded separately.

Choose the tetrahedral vertices $(+++),(+--),(-+-),(--+)$ divided by $\sqrt3$. Denote the common operator inside the brackets in Eq.~(\ref{simplex}) by $H_0=P+\sum_j K_jPK_j$ and let $h_i=\operatorname{Tr}(Q_i H_0)$. Then $4\mathbf f_a=h+Rn_a$. Multiplying each equation on the right by $n_a^\top$ and summing over the vertices gives
\begin{equation}
 R=3\sum_a\mathbf f_a n_a^\top,\qquad
 \operatorname{tr}\mathcal D=3\sum_a n_a^\top\mathbf f_a,\qquad
 \mathcal D=\operatorname{sym}R+\Delta .
 \label{four}
\end{equation}
Knowing the four vectors fixes $R$, which on the common path at $t=2$ equals $2A$. Equation~(\ref{range}) then gives the closure for this record. The four projections alone leave the symmetric response ambiguous even though they determine the trace. To see this, set the outgoing first moments on $H_0$ to zero and take $U=\epsilon\operatorname{diag}(1,-1,0)$. The projections remain unchanged because each $n_a^\top U n_a$ vanishes. Such assignments are possible for small $\epsilon$ since the nonzero lower-right block of $H_0$ makes it independent of the three $T_j$.

The four vectors need not determine $\mathcal J$ even when $j$ is known. In the transparent family, take $(\phi_x,\phi_y,\phi_z)=(\pi/2,-\pi/2,0)$ for one port and interchange the first two phases for the other. Both transmit each of $d,K_xd,K_yd,K_zd$ up to a phase, so $h=0$ for both. They share $R=\operatorname{diag}(8/15,8/15,0)$ and $j=0$ but have opposite responses $\mathcal J=\pm\operatorname{diag}(8/15,-8/15,0)$.

To complete the tensor in Eq.~(8) of the Letter, the unmodulated beam supplies $\Delta_{ij}=\int s_i s_j(|Sd|^2-|d|^2)d\Omega$. Measuring $u=\Delta_{xx}-\Delta_{zz}$, $v=\Delta_{yy}-\Delta_{zz}$ and $\Delta_{xy},\Delta_{xz},\Delta_{yz}$ suffices because tracelessness fixes $\Delta_{zz}=-(u+v)/3$. Adding $u,v$ to this value recovers the other two diagonal entries. All five moments refer to the calibrated total output, including the direct beam and its interference with the scattered field, both absent in dark-field detection. The displacement information radiation pattern in Refs.~\cite{maurer2023,maurer2024} describes the angular density of information about a translation. Including the scattering phases in the corrected outgoing plane-wave amplitudes leaves the angle-integrated localization parameter unchanged.

Reciprocity also allows reconstruction by time reversal. The antiunitary operator $\Theta=JS$ satisfies $\Theta^2=I$ and $S\Theta=J$. It follows that $\Theta K_i\Theta=-B_i=Q_i-K_i$, $\Theta B_i\Theta=-K_i$ and $\Theta Q_i\Theta=Q_i$. Since time reversal preserves real inner products,
\begin{equation}
 R_{ij}(\Theta d)=2\operatorname{Re}\langle Q_i d,(Q_j-K_j)d\rangle
 =2\mathcal D_{ij}-R_{ij}(d) .
\end{equation}
Averaging the two response matrices thus gives the recoil tensor, provided the full time-reversed output $JSd$ is prepared and masked for four further vector measurements. A single return of the unmodulated field does not measure its response to the masks.

\section{Exchange ports and focused beams}

Two examples illustrate what the angular correction in Eq.~(8) of the Letter contributes. It distinguishes ports with identical force readings in Fig.~4(c) and reverses the sign of several components of the mask response in Fig.~3.

\subsection{Two reciprocal exchanges}

For the input $d=m_3^{(z)}$, the four fields $d$, $K_xd$, $K_yd$, and $K_zd$ are mutually orthogonal. Normalize them and exchange them, in order, with
\begin{equation}
 (m_7^{(a)},m_{10}^{(z)},m_{14}^{(z)},m_{18}^{(z)}),\qquad a=x\ \mathrm{or}\ z ,
\end{equation}
leaving the orthogonal complement fixed. In both bases $J$ acts by conjugation with signs $(-,+,+,+)$, so the exchange is reciprocal. Parity makes the first moment of each outgoing basis field vanish, and the separation in multipole order eliminates all first-moment cross terms. The two exchanges therefore give identical forces for every field in the four-dimensional input space.

For an azimuthal harmonic of order $l$, the axial second moment is $t_l=\kappa_{l-1}^2+\kappa_l^2$ and each transverse moment is $(1-t_l)/2$. In particular, $A_{zz}=t_3=7/15$. Adding the incident and outgoing angular tensors gives $\mathcal D_{zz}=t_3+t_7$ or $t_3+(1-t_7)/2$. Axial symmetry of the incident intensity gives $A=\operatorname{diag}(4,4,7)/15$ for both exchanges. The four force vectors fix $R=2A$, so the projected interval for $\mathcal D_{zz}$ is $[7/15,22/15]$ in both cases.

At fixed force readings, exchanging the angular corrections alone shifts the reconstructed axial recoil by $0.239819$. Integration over 28 polar nodes and 57 azimuths gives identical force vectors and $t=2$ for both exchanges to numerical precision.

\subsection{Focus and multipole calculations}

For the cluster and the twelve silica sphere configurations, a single objective with $g=\cos\beta=0.45$ and unit filling focuses light linearly polarized along $x$. For $s_z>g$ the normalized angular spectrum is proportional to
\begin{equation}
 \sqrt{s_z}\exp[(s_z^2-1)/(1-g^2)]
 \left(1-\frac{s_x^2}{1+s_z},-\frac{s_xs_y}{1+s_z},-s_x\right).
\end{equation}
The spectrum vanishes outside the cone. Within it the polarization vector $\hat{\mathbf x}-s_x(\mathbf s+\hat{\mathbf z})/(1+s_z)$ has unit norm because $\|\mathbf s+\hat{\mathbf z}\|^2=2(1+s_z)$. The intensity therefore depends only on $s_z$ and is unaffected by the translation phase at $Z=k\Delta z$. Hence $A$ is diagonal with $A_{xx}=A_{yy}$, irrespective of the scatterer's symmetry. The powers $p_i^\pm$ transmitted by the two masks, in units of $P_0$, give $A_{ii}=2(p_i^++p_i^-)-1$. For this beam the diagonal entries are approximately $(0.136964,0.136964,0.726073)$. For a general beam the off-diagonal moments require separate calibration of the incident field.

The rigid cluster consists of three spheres with radii $(0.54,0.67,0.46)$ in units of $1/k$ and respective real refractive indices $(1.62,2.51,3.43)$. An axial displacement adds $(0,0,Z)$ to the dimensionless center coordinates
\begin{equation}
 (-0.91,0.04,0.16),\quad(0.54,0.72,-0.38),\quad(0.31,-0.69,0.22).
\end{equation}
We used the multiple-sphere transition matrix~\cite{mackowski1996} in the helicity basis of treams~\cite{beutel2024}. With single-sphere transition blocks $T_0$ and translations $W$, we solved $(I-T_0W)T=T_0$ for the cluster matrix using row-norm balancing and retaining multipoles through order nine. Angular quadrature used 19 Gauss nodes in each of $[-1,g]$ and $[g,1]$ and 41 azimuths. We integrated the Maxwell stress over a sphere of radius $3.4/k$ on a $24\times49$ grid to obtain the force. Figure~3 of the Letter covers 97 positions from $-12$ to 12 in steps of 0.25, with tetrahedral data at $Z=-6,0,8$.

The twelve single-sphere cases combine radii of 70, 120 and 170~nm, wavelengths of 1064 and 1550~nm, and $Z=0,-6$. The fused-silica dispersion relation gives real indices of 1.449631 and 1.444024, respectively~\cite{malitson1965}. The lossless calculation retained multipoles through order eight, extending to order nine after multiplication by a direction cosine. Angular quadrature used 18 polar nodes per interval and 39 azimuths. We integrated the stress over a sphere of radius $1.62/k$ on an $18\times35$ grid. For both systems the angular correction is the difference between total outgoing and incident intensities for the original beam, integrated with weight $s_i s_j$.

At $Z=-6$, angular redistribution more than offsets both negative transverse force differences [Table~\ref{components} and Fig.~3(d) of the Letter]. The corrections cancel in the trace throughout the scan, where the two determinations of $t$ agree to within $3\times10^{-13}$.

\begin{table}
\caption{\label{components}Rigid cluster at $Z=-6$. All entries are multiplied by $10^3$. The last column uses the four force vectors and five angular moments.}
\begin{ruledtabular}
\begin{tabular}{crrr}
Component & $\operatorname{sym}R$ & $\Delta$ & $\mathcal D$\\
\hline
$xx$ & $-9.057327$ & $12.875305$ & $3.817978$\\
$yy$ & $-12.482967$ & $18.638787$ & $6.155820$\\
$zz$ & $48.188784$ & $-31.514093$ & $16.674691$\\
$xy$ & $0.157171$ & $-0.601610$ & $-0.444439$\\
$xz$ & $-1.606323$ & $2.142760$ & $0.536436$\\
$yz$ & $-1.619326$ & $3.280237$ & $1.660911$\\
\end{tabular}
\end{ruledtabular}
\end{table}

\subsection{Bounds from the tetrahedral forces}

At each vertex the three force contributions already include the power split, so we summed them without further normalization. We used the four force vectors in Eq.~(\ref{four}) and the incident moment $A$ to evaluate the projection in Eq.~(\ref{proj}). For the cluster at $Z=-6$, $R_{xy}=3.186\times10^{-4}$ and $R_{yx}=-4.254\times10^{-6}$. Transposing $R$ changes the projected fields even though it preserves $\operatorname{sym}R$. Along $x$, the paired masks alone give a lower bound of $1.4974\times10^{-4}$. Including the other two pupil directions raises the lower bound to $1.5313\times10^{-4}$ and gives an upper bound of $0.02556$. The recoil in this direction is $0.003818$, so the single-axis bound accounts for only $3.92\%$ of it.

\begin{table}
\caption{\label{bounds}Directional lower bounds from four force vectors. The last twelve rows identify silica spheres by vacuum wavelength $\lambda$ and radius $a$ in nm. Each $b_i=100(\mathcal D_\parallel)_{ii}/t$ gives the lower endpoint as a percentage of the trace. The upper endpoint is $t(b_i/100+w/t)$. The last column compares the interval width with the trace alone.}
\begin{ruledtabular}
\begin{tabular}{lrrrrrrr}
System or $\lambda$ & $a$ & $Z$ & $t$ & $b_x$ (\%) & $b_y$ (\%) & $b_z$ (\%) & $w/t$\\
\hline
Cluster &  & $-6$ & $0.02665$ & $0.5746$ & $1.072$ & $3.012$ & $0.9534$ \\
Cluster &  & $0$ & $0.05802$ & $0.1513$ & $0.1604$ & $1.420$ & $0.9827$ \\
Cluster &  & $8$ & $0.01734$ & $0.9980$ & $1.302$ & $0.02572$ & $0.9767$ \\
Exchange $z$ &  &  & $2.000$ & $13.33$ & $13.33$ & $23.33$ & $0.5000$ \\
Exchange $x$ &  &  & $2.000$ & $13.33$ & $13.33$ & $23.33$ & $0.5000$ \\
1064 & 70 & $0$ & $2.943\times10^{-4}$ & $7.088\times10^{-4}$ & $6.446\times10^{-4}$ & $0.006095$ & $0.9999255$ \\
1064 & 70 & $-6$ & $1.363\times10^{-4}$ & $0.4729$ & $0.8644$ & $0.5944$ & $0.9807$ \\
1064 & 120 & $0$ & $0.006821$ & $0.01659$ & $0.01505$ & $0.1409$ & $0.99827$ \\
1064 & 120 & $-6$ & $0.003168$ & $0.4831$ & $0.9163$ & $1.098$ & $0.9750$ \\
1064 & 170 & $0$ & $0.04440$ & $0.1100$ & $0.09953$ & $0.9126$ & $0.9888$ \\
1064 & 170 & $-6$ & $0.02074$ & $0.4755$ & $0.9789$ & $2.478$ & $0.9607$ \\
1550 & 70 & $0$ & $3.069\times10^{-5}$ & $7.376\times10^{-5}$ & $6.713\times10^{-5}$ & $6.361\times10^{-4}$ & $0.9999922$ \\
1550 & 70 & $-6$ & $1.421\times10^{-5}$ & $0.4630$ & $0.8426$ & $0.5131$ & $0.9818$ \\
1550 & 120 & $0$ & $7.524\times10^{-4}$ & $0.001815$ & $0.001650$ & $0.01558$ & $0.99981$ \\
1550 & 120 & $-6$ & $3.487\times10^{-4}$ & $0.4778$ & $0.8777$ & $0.6670$ & $0.9798$ \\
1550 & 170 & $0$ & $0.005686$ & $0.01381$ & $0.01254$ & $0.1175$ & $0.99856$ \\
1550 & 170 & $-6$ & $0.002640$ & $0.4839$ & $0.9138$ & $1.038$ & $0.9756$ \\
\end{tabular}
\end{ruledtabular}
\end{table}

The four force vectors halve the interval $[0,t]$ for either exchange but narrow it by only $4.66\%$, $1.73\%$ and $2.33\%$ for the three cluster positions (Table~\ref{bounds}). For the spheres the reduction ranges from $0.00078\%$ to $3.93\%$. Cross terms have no discernible effect on the axial bounds for spheres or exchanges.

For an on-axis sphere, symmetry gives $f_x(P)=f_y(P)=0$, so both squared-force bounds vanish transversely. For the $120\,\mathrm{nm}$ sphere at $1064\,\mathrm{nm}$ and $Z=-6$, the negative response $R_{xx}=-0.00290$ gives the positive bound $(\mathcal D_\parallel)_{xx}=1.53\times10^{-5}$. Along $z$ the squared mean force gives the tighter bound, $f_z(P)^2=4.00\times10^{-5}>(\mathcal D_\parallel)_{zz}=3.48\times10^{-5}$.

\subsection{Recoil from field derivatives and angular moments}

To calculate recoil independently of the forces, we used the real Gram matrix of the laboratory output derivatives. A displacement changes only the scattered field. For the focused beams we used both analytic derivatives $i(SK_i-K_iS)d$ and field differences at dimensionless displacements $(-2,-1,1,2)h$ with weights $(1,-8,8,-1)/(12h)$ and $h=0.002$. For the two exchange ports we used the operators directly and the closed expression above.

The phase quadrature drops out on averaging the forces at a tetrahedral vertex. To recover it we retained 38 individual forces from four protocols at each of the three cluster positions and for the $120\,\mathrm{nm}$ sphere at $1064\,\mathrm{nm}$ and $Z=-6$.

All these fields have the form $u=\sum_{\mu=0}^3 c_\mu v_\mu$ in the basis $(d,K_xd,K_yd,K_zd)$. Each force component is a Hermitian form $f_i=c^\dagger H_i c$ with $(H_i)_{\mu\nu}=\langle v_\mu,Q_i v_\nu\rangle$. Listing the diagonal entries first, then the real and imaginary parts of the upper off-diagonal entries, each in lexicographic order, gives the design row
\begin{equation}
 X(c)=\big((|c_\mu|^2)_\mu,\ (2\operatorname{Re}\bar c_\mu c_\nu)_{\mu<\nu},
               \ (-2\operatorname{Im}\bar c_\mu c_\nu)_{\mu<\nu}\big).
 \label{design}
\end{equation}
For an equal split into $q$ branches before masking, each coefficient vector has the form $c=(1,v^\top)^\top/(2\sqrt q)$. For the three simplex schemes of Sec.~S7, $v=n$ for a single branch and $v=n+i\sqrt{q-1}\,e_h$ otherwise. The axial pairs, the triangle with an axial pair, and the tetrahedron contribute 6, 8 and 12 readings, respectively. The planar vertices have azimuths $0^\circ,120^\circ,240^\circ$ about $z$ measured from $x$, with $e_h=\pm\hat z\times n$. At each tetrahedral vertex the three $e_h$ are $120^\circ$ apart, starting from the projection of $+\hat z$ onto $n^\perp$.

The remaining 12 readings reuse the axial masks in four groups of three. Starting with $v=-\hat x,-\hat y,-\hat z$ as the reference group, we reverse one slope at a time. Each branch receives one third of the source power, so six times the change in group force gives the corresponding column of $R$.

After normalization by $c_0$ the 38 fields represent only 24 distinct directions in coefficient space. Each Hermitian matrix $H_i$ has four real diagonal entries and six complex off-diagonal entries. The rank of $X$ is 16, so the readings determine all of them. In particular, $2(H_i)_{0l}=R_{il}+i\mathcal J_{il}$ gives both quadratures for $l=1,2,3$. For each coordinate axis and $(1,1,1)/\sqrt3$ we evaluated Eq.~(\ref{tilt}) with $c_\pm=(1,\pm\xi n^\top)^\top/2$ and $\xi=1,i,\alpha/|\alpha|$. The midpoint error stayed within $\delta/2$ for every direction and configuration.

Knowing both quadratures still leaves some recoil outside the measured subspace. For these four configurations the smallest eigenvalue of $\mathcal D-L$ was $4.16\times10^{-4}$, using the displacement derivatives for $\mathcal D$ [Eqs.~(\ref{complexgram}) and (\ref{squares})].

For all 17 configurations, both references satisfied the diagonal and off-diagonal bounds. The paired and tetrahedral masks gave the same $R$ to numerical precision.

\begin{table}
\caption{\label{errors}Reconstruction at fixed resolution. Each column gives the largest absolute error in a tensor entry or relative Frobenius error over the 15 dielectric cases (three cluster positions and twelve sphere configurations) or the two exchange ports.}
\begin{ruledtabular}
\begin{tabular}{lcccc}
&\multicolumn{2}{c}{Integrated $\Delta$}&\multicolumn{2}{c}{Five moments}\\
Reference & Absolute & Relative & Absolute & Relative\\
\hline
Dielectric, analytic &$1.33\times10^{-15}$&$6.77\times10^{-13}$&$1.28\times10^{-15}$&$5.70\times10^{-13}$\\
Dielectric, difference &$2.08\times10^{-13}$&$6.12\times10^{-12}$&$2.08\times10^{-13}$&$6.11\times10^{-12}$\\
Exchange, direct &$4.22\times10^{-15}$&$4.20\times10^{-15}$&$4.33\times10^{-15}$&$4.29\times10^{-15}$\\
Exchange, closed &$5.33\times10^{-15}$&$4.55\times10^{-15}$&$5.11\times10^{-15}$&$4.39\times10^{-15}$\\
\end{tabular}
\end{ruledtabular}
\end{table}

At fixed resolution the five angular moments reproduce the tensor as closely as direct integration of $\Delta$ (Table~\ref{errors}). We measure relative error by $\|\mathcal D_{\rm rec}-\mathcal D_{\rm ref}\|_F/\|\mathcal D_{\rm ref}\|_F$. To see the effect of truncation, consider the cluster at $Z=-6$. Raising the multipole cutoff from 9 to 12 shifted the finite-difference trace by $3.14\times10^{-10}$, much more than refining the grid or halving the step (both below $2\times10^{-13}$). For the $120\,\mathrm{nm}$ sphere at $1064\,\mathrm{nm}$ and $Z=-6$ the analytic trace was insensitive to grid refinement and a cutoff increase to ten, and the finite-difference trace agreed with it to numerical precision on halving the step.

\section{Resources and experimental tolerances}

Reducing the number of settings in Eq.~(13) of the Letter need not reduce the noise at fixed source power. Each force projection carries a weight $w_a$ and takes a fraction $\tau_a$ of the total time $T$. The mask transmits a power fraction $p_a=\operatorname{Tr}G_a$, of which the subsequent optics transmit a fraction $\eta_a$. For independent white readout noise of variance $v/(T\tau_a)$ per reading, the noise coefficient in normalized units is $v_f=(c/P_0)^2v$. After correcting for transmission, the readout contribution to the variance of $\operatorname{tr}D/(\hbar k)$ obeys
\begin{equation}
 \frac vT\sum_a\frac{g_a^2}{\tau_a}\ \ge\ \frac vT\left(\sum_a |g_a|\right)^2,\qquad
 g_a=w_a/\eta_a .
\end{equation}
Allocating time in proportion to the absolute calibrated weights, $\tau_a\propto |g_a|$, attains equality. With ideal transmission each block contributes $4q$ to their sum, so all three simplex schemes attain $144v/T$ at fixed source power. If only one output of a balanced three-port combiner reaches the sample, $\eta_a=1/3$ for the tetrahedron and calibration raises the variance to $1296v/T$. Sequential illumination avoids this loss at the cost of twelve pure-field segments for four settings, excluding switching time.

The comparison changes at fixed energy delivered to the sample. With equal time per setting, the sample receives a fraction $\alpha=\sum_a\tau_a\eta_a p_a$ of the source energy. The masks reject $\sum_a\tau_a(1-p_a)$ and the other ports carry $\sum_a\tau_a(1-\eta_a)p_a$. The six masks transmit $\alpha=1/3$ and the ideal tetrahedron $1/2$. To deliver the same energy $P_0T/3$, we scale the source power by $1/(3\alpha)$ and refer the readings back to $P_0$. The variance then scales by $(3\alpha)^2$, giving a tetrahedral coefficient of 324 for either optical path, 2.25 times the six-mask value.

For the projection $y_a=n_a^\top\mathbf f_a$, the sign of a gain error and the direction of a displacement can vary independently across settings. Assigning the full fractional trace error $\epsilon$ to either source gives the first-order tolerances
\begin{equation}
 |\delta g|_{\max}=\frac{\epsilon t}{\sum_a|w_a y_a|},\qquad
 |\delta r|_{\max}=\frac{\epsilon t}{k\sum_a|w_a|\|\nabla_\rho y_a\|}.
\end{equation}
The bounds correspond to fractional gain errors or displacements along the local gradients with signs chosen to maximize the total bias. A small rotation of the readout axis couples instead to the transverse force $(I-n_an_a^\top)\mathbf f_a$.

At $P_0=100\,\mathrm{mW}$ the twelve spheres span $4.74\,\mathrm{fN}$ to $14.81\,\mathrm{pN}$ in equivalent recoil force $P_0t/c$. For the $120\,\mathrm{nm}$ sphere at $1064\,\mathrm{nm}$ and $Z=-6$, two tetrahedral projections give $+596.84\,\mathrm{fN}$ each and two give $-420.71\,\mathrm{fN}$ each. Their weighted sum is $1056.82\,\mathrm{fN}$. A one-percent trace error allows $0.173\%$ in gain, $0.359\,\mathrm{nm}$ in position or $1.22\,\mathrm{mrad}$ in projection direction, taken separately. For independent readout errors of equal rms amplitude, the allowance is $1.76\,\mathrm{fN}$ per setting. At $1550\,\mathrm{nm}$ the $70\,\mathrm{nm}$ sphere at $Z=-6$ allows a displacement of only $0.041\,\mathrm{nm}$ at the same tolerance.

For the $120\,\mathrm{nm}$ sphere at $1064\,\mathrm{nm}$ and $Z=-6$, the axial force switches between $1.365\,\mathrm{pN}$ and $0.397\,\mathrm{pN}$, so the particle can move between readings. To first order the displacements $\delta\mathbf r_a$ shift the inferred trace by $3k\sum_a(\nabla_\rho y_a)^\top\delta\mathbf r_a$. A common offset changes the measurement position but leaves Eq.~(\ref{four}) exact there. The gradients then add before we take the norm, reducing the sensitivity to $3k\|\sum_a\nabla_\rho y_a\|$ and raising the one-percent tolerance relative to the nominal position to $6.52\,\mathrm{nm}$.

Weak scatterers place particular demands on gain calibration. For $Q_i=O(\epsilon_s)$, terms linear in the scattering amplitude can dominate individual forces and cancel in the trace, leaving a signal of order $\epsilon_s^2$. The Rayleigh law $\epsilon_s\propto(ka)^3$ then amplifies independent gain errors as $(ka)^{-3}$ for nonzero leading coefficients. The same scaling holds for position errors when the first-order gradient is nonzero. Outside the Rayleigh regime the tolerances depend on the actual gradients and trace.

\subsection{Mechanical support and collection angle}

To estimate the motion between settings, consider an isotropic spring of stiffness $K_{\rm ext}$ preloaded to balance the mean force $\overline{\mathbf F}(0)$ of the sequence at the nominal position. We neglect scattering by the support, thermal motion and feedback dynamics. In setting $a$ the quasistatic displacement satisfies
\begin{equation}
 K_{\rm ext}\delta\mathbf r_a=\mathbf F_a(\delta\mathbf r_a)-\overline{\mathbf F}(0).
\end{equation}
The bias depends on whether the particle equilibrates under a mixture or under each constituent field in turn. In the vertex order of Eq.~(\ref{four}), define
\begin{align}
 p_a&=(\hat z-n_a n_{az})/\|\hat z-n_a n_{az}\|,\qquad
 \theta_{ah}=\alpha_a+2\pi h/3,\quad h=0,1,2,\\
 e_{ah}&=p_a\cos\theta_{ah}+(n_a\times p_a)\sin\theta_{ah}.
 \label{triangle}
\end{align}
Rotating the three complex masks at vertex $a$ by $\alpha_a$ leaves the two-point kernel in Eq.~(\ref{mask-kernel}) unchanged at fixed position. When the particle equilibrates under each field separately, the forces sample different positions and their average can depend on $\alpha_a$. Each mask then receives the full source power in turn, so its field amplitude is $\sqrt3$ times that in one branch of the equal three-way split.

For the $120\,\mathrm{nm}$ sphere at $1064\,\mathrm{nm}$, $Z=-6$ and $100\,\mathrm{mW}$, the mean axial forces are $0.646\,\mathrm{pN}$ for the six masks and $0.881\,\mathrm{pN}$ for either tetrahedral sequence. At $1\,\mathrm{mN/m}$ the trace bias is $+0.622\%$ for the six masks and $+0.860\%$ when the sphere equilibrates under each of the four mixtures.

\begin{figure}
\includegraphics[width=\linewidth]{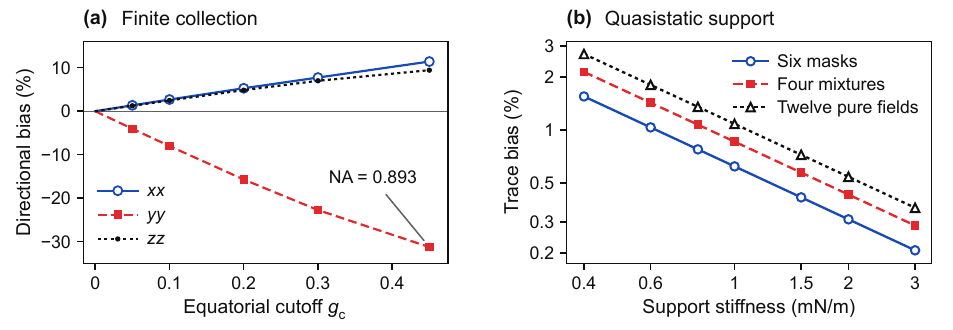}
\caption{\label{bias}Silica sphere of radius $120\,\mathrm{nm}$ at $1064\,\mathrm{nm}$ and $Z=-6$. (a) Relative bias of each diagonal recoil component when the force readout is complete and the angular measurement misses $|s_z|<g_c$. (b) Trace bias at $100\,\mathrm{mW}$ for a preloaded support. The sphere equilibrates separately for each of the six masks, four mixtures or twelve pure fields. For the pure fields, $\alpha_a=0$ at every vertex.}
\end{figure}

With twelve separate equilibria, the bias reaches $+1.085\%$ for $\alpha_a=0$ at every vertex [Fig.~\ref{bias}(b)]. A $60^\circ$ rotation of only the two triangles with $n_{az}<0$ reduces it to $+0.888\%$, whereas rotating only those with $n_{az}>0$ raises it to $+1.387\%$. The biases agree to the digits shown at cutoffs 8 and 10 (18 and 22 polar nodes per interval, 23 and 29 azimuths).

A stiffer support reduces quasistatic shifts [Fig.~\ref{bias}(b)]. Switching rapidly among the three fields at one vertex still allows the particle to move before the next vertex is measured. To suppress motion by switching alone, the optics and force detector must resolve all settings within a complete sequence much shorter than $1/\Omega_m$, where $\Omega_m$ is the mechanical angular frequency.

In Fig.~\ref{bias}(a) two objectives collect $|s_z|\ge g_c$, each with numerical aperture $\sqrt{1-g_c^2}$. We include the direct beam and its interference with the scattered field, assigning zero intensity to the missing belt without renormalization. For $0\le g_c\le0.45$ the belt contains only scattered light. Its second moment $M_m=\int_{\rm miss}\mathbf s\mathbf s^\top|Sd|^2d\Omega$ is positive semidefinite, with trace equal to the missed power fraction $p_m$ and $(M_m)_{zz}\le g_c^2p_m$.

Let $\Delta_{\rm ap}$ denote the truncated reading minus the complete one. If the same aperture limits the momentum flux used to infer the masked forces~\cite{scFarre2010,scThalhammer2015}, Eq.~(\ref{force}) gives
\begin{align}
 \Delta_{\rm ap} f_i(u)&=\int_{\rm miss}s_i|Su|^2d\Omega,\nonumber\\
 (\Delta_{\rm ap} R)_{il}&=2[\Delta_{\rm ap} f_i(u_{l+})-\Delta_{\rm ap} f_i(u_{l-})],\\
 \Delta_{\rm ap}\mathcal D&=\operatorname{sym}\Delta_{\rm ap}R+(p_m/3)I-M_m .
 \label{belt}
\end{align}
The last two terms remove the traceless part of the missing second moment. With complete force measurements, $\Delta_{\rm ap}R=0$, so the reconstructed trace remains exact even when the individual components are biased. At $g_c=0.45$, missing only about $0.071\%$ of the unmasked power changes the diagonal entries along $x,y,z$ by $+11.43\%,-31.26\%,+9.44\%$, respectively.

If the aperture also limits the six force readings, the correction depends on the first moment missed for each mask and cannot be inferred from the unmasked power loss alone. At $g_c=0.45$ the trace bias is then $+1.720\%$ and the $yy$ bias is $-28.93\%$ at both multipole cutoffs 8 and 10 (11 and 16 polar nodes per interval, 21 and 27 azimuths).

\subsection{Cold absorption}

Suppose the object absorbs light into initially empty internal channels that move with it, with no reemission or other escape of momentum. The isometry $V=(S,L)^\top$ maps the input to external and internal outputs. Only the external channels carry momentum away, so $K_i'=K_i\oplus0$. The laboratory derivatives are $i(VK_i-K_i'V)d$. In their real Gram matrix the incident term still sums to unity by $V^\dagger V=I$, but the outgoing term now sums to $\|Sd\|^2$. The interference terms contain the same operator $S^\dagger K_iS$ as the mean force. Hence
\begin{equation}
 t=\operatorname{tr}R-P_{\rm abs}/P_0,\qquad P_{\rm abs}/P_0=1-\|Sd\|^2 .
\end{equation}
The absorbed power fraction is the one additional quantity needed to infer the trace from mean forces in this model.
\bibliography{refs}